\documentclass[11pt,letterpaper]{article}
\usepackage[margin=1in]{geometry}

\usepackage{amsmath, amsthm, amsfonts, amssymb}
\usepackage{dsfont}
\usepackage{autobreak}
\allowdisplaybreaks[4]
\usepackage{booktabs}
\usepackage{url}
\usepackage{appendix}
\usepackage{subfigure}
\usepackage{graphicx}
\usepackage{enumitem}
\usepackage[ruled, linesnumbered]{algorithm2e}

\usepackage{xcolor}
\usepackage[
    hypertexnames=false,
    colorlinks=true,
    linkcolor=blue,
    citecolor=blue,
    urlcolor=blue
]{hyperref}

\usepackage{tikz}
\usetikzlibrary{calc}

\newtheorem{theorem}{Theorem}[section]
\newtheorem{corollary}[theorem]{Corollary}
\newtheorem{lemma}[theorem]{Lemma}
\newtheorem{proposition}[theorem]{Proposition}
\newtheorem{definition}[theorem]{Definition}

\newenvironment{proofof}[1]{\begin{proof}[Proof of #1]}{\end{proof}}

\newcommand{\R}{\mathbb{R}}

\newcommand{\eps}{\varepsilon}
\newcommand{\alg}{\mathrm{ALG}}
\newcommand{\opt}{\mathrm{OPT}}
\renewcommand{\tilde}{\widetilde}
\renewcommand{\emptyset}{\varnothing}
\DeclareMathOperator{\E}{\mathbb{E}}
\newcommand{\pois}{\operatorname{Pois}}

\DeclareMathOperator{\rk}{rk}
\newcommand{\cx}{\mathrm{cx}}
\newcommand{\rh}{\mathrm{rh}}
\newcommand{\ind}{\mathbf{1}}

\title{Optimal Non-Adaptive Prophet Inequalities for Laminar Matroids}
\author{Tianle Jiang\thanks{Supported by NSF grant IIS-2402823.}\\
Duke University\\
\texttt{tianle.jiang@duke.edu}
}
\date{}

\begin{document}

\maketitle

\begin{abstract}
    We determine the exact competitive ratio of non-adaptive algorithms for laminar matroid prophet inequalities. The optimal ratio is $\approx 2.179$ for truncated partition matroids and approaches a limiting ratio of $\approx 2.317$ as the maximum number of nested constraints increases, closing the previous gap of $[2.217,6.311]$. The tight bounds are obtained by a refined analysis of the same algorithm used in prior work, which is essentially a non-adaptive online contention resolution scheme that sets thresholds in advance, and ensures that every item is accepted with probability exactly equal to the optimal ex-ante solution divided by the competitive ratio. 
    
    Moreover, while the original algorithm needs to know the arrival order when computing the thresholds, we prove that an order-oblivious non-adaptive algorithm can achieve the same competitive ratio, by simply running the known-order algorithm on a certain worst-case arrival order. Finally, we show that the same algorithm fails to be competitive when applied to graphic matroids or knapsack constraints.
\end{abstract}

\section{Introduction}
\label{sec:intro}

Prophet inequalities model a natural class of online decision-making problems under uncertainty. In the classical single-choice setting, items arrive online in sequence and reveal their values, which are drawn independently from known distributions. The algorithm must irrevocably decide whether to accept or discard an item upon its arrival, and can accept at most one item. The goal is to maximize the expected value of the accepted item, and the performance is measured by comparing against a prophet who knows all realizations in advance and accepts the largest realized value. The classical algorithms of Krengel and Sucheston~\cite{Krengel_Sucheston1978}, Samuel-Cahn~\cite{Samuel_Cahn1984}, Kleinberg and Weinberg~\cite{stoc/KleinbergW12} achieve the optimal competitive ratio of $2$, and the latter two only set a single threshold based on the input distributions.

In the more general matroid prophet inequality problem, the algorithm can accept multiple items subject to the constraint that the accepted items form an independent set of a given matroid. For this setting, Kleinberg and Weinberg~\cite{stoc/KleinbergW12} give the optimal $2$-competitive algorithm, matching the performance for the single-choice setting. Their algorithm sets thresholds adaptively: when each item arrives, the threshold for accepting it depends on previous realizations and decisions.

Recently there has been increasing interest in what competitive ratio can be achieved by \textbf{non-adaptive algorithms}, that is, all thresholds must be fixed in advance. In the standard \emph{non-adaptive} model proposed by Chawla et al.~\cite{sagt/ChawlaGKM24} and subsequently studied in Pashkovich and Sayutina~\cite{dam/PashkovichS26} and Jiang~\cite{corr/Jiang26}, after setting the thresholds, the algorithm must accept an item if its realized value exceeds its corresponding threshold and accepting it preserves independence of the set of accepted items. In this model, there is an $\Omega(\log n/\log\log n)$ lower bound on the competitive ratio, implied by a lower bound for online contention resolution schemes on gammoids~\cite{soda/FeldmanSZ16}; and recently Jiang~\cite{corr/Jiang26} showed that even for many simpler matroids such as truncated partition, laminar, transversal, and graphic matroids, the classical competitive ratio of $2$ cannot be achieved. 

Alternatively, an \emph{almost non-adaptive} algorithm still fixes thresholds in advance, but may in addition impose a more restrictive feasibility constraint~\cite{soda/FeldmanSZ16,corr/KP26}. It can therefore reject an item even when it exceeds its threshold and accepting it preserves independence in the original matroid. With this additional freedom, Feldman et al.~\cite{soda/FeldmanSZ16} obtained a competitive ratio of $4$; Kalantarzadeh and Pashkovich~\cite{corr/KP26} recovered the classical optimal ratio of $2$ for every matroid, and Abdi et al.~\cite{corr/abs-2611-30933} recently show that this even holds against an almighty adversary.

Prophet inequalities have long been used as a tool for Bayesian mechanism design~\cite{aaai/HajiaghayiKS07,stoc/ChawlaHMS10, focs/DuettingFKL17}. Being non-adaptive enables application to broader settings. For example, as explained in Chawla et al.~\cite{sagt/ChawlaGKM24}, for a single constrained-additive buyer who may purchase multiple items subject to a matroid constraint, only non-adaptive prophet inequalities can be transferred into truthful mechanisms, while in adaptive algorithms the threshold for an item can depend on the buyer's previous purchases and hence destroys truthfulness. Banihashem et al.~\cite{sigecom/BanihashemHK025} established the connection between almost non-adaptive prophet inequalities and delegation with combinatorial constraints. Further, the distinction between non-adaptive and almost non-adaptive matters. Chawla and Miller~\cite{sigecom/ChawlaM16} use almost non-adaptive prophet inequalities and call the resulting mechanism \emph{demand-limiting}. They point out that it can forbid a buyer from purchasing a set that is feasible for her. Such a restriction is unnatural in practice when the seller intends to offer all available items at posted prices and let the buyer choose. Applying a non-adaptive prophet inequality can resolve this concern.

Constant competitive ratios are known for several natural classes of matroids~\cite{sagt/ChawlaGKM24, dam/PashkovichS26, corr/Jiang26}, yet there are still large gaps between the known lower and upper bounds. For graphic matroids, the ratio is between $3$ and $8$. For laminar matroids (see formal definitions in Section~\ref{sec:mpi}), Jiang~\cite{corr/Jiang26} studies an algorithm based on a simple non-adaptive online contention resolution scheme (OCRS), which we call Non-adaptive Greedy OCRS (see Section~\ref{sec:ocrs} for details). The algorithm sets thresholds to ensure that every item is accepted with probability exactly equal to an optimal ex-ante solution divided by the target competitive ratio. He shows that it achieves the tight competitive ratio of $\approx 2.179$ for truncated partition matroids where every local partition has rank 1. The tight analysis reveals an intricate connection to the expectation of capped Poisson-binomial variables. For truncated partition matroids and general laminar matroids, the competitive ratio is proved to be in $[2.179, 3]$ and $[2.217, 6.311]$, respectively. The upper bounds are obtained using relatively crude analysis of the same algorithm, and it is conjectured that a refined analysis could lead to tight competitive ratios.

\subsection{Our Results}
\label{sec:results}

We show that the algorithm in Jiang~\cite{corr/Jiang26} based on the Non-adaptive Greedy OCRS is optimal for laminar matroids, and settle the exact competitive ratio. More generally, we characterize the tight competitive ratio parameterized by the number of nested sets containing an item. 

Formally, suppose each item belongs to at most $T+1$ sets of the laminar family, so $T=0$ corresponds to partition matroids, $T=1$ corresponds to truncated partition matroids, and $T\to\infty$ corresponds to general laminar matroids. Write $\alpha_T$ for the largest fraction of the prophet's expected value that non-adaptive thresholds can guarantee on this class; hence the optimal competitive ratio is $1/\alpha_T$. Our analysis gives matching upper and lower bounds for every $T$. Table~\ref{tab:ratios} illustrates the dependence on $T$. The limiting value $1/\alpha_\infty$ gives the optimal ratio for general laminar matroids.

\begin{table}[ht]
    \centering
    \begin{tabular}{|c|c|c|c|c|c|c|c|}
        \hline
        $T$ & $1$ & $2$ & $3$ & $4$ & $5$ & $10$ & $\infty$ \\
        \hline
        Ratio & $2.179$ & $2.246$ & $2.277$ & $2.293$ & $2.303$ & $2.316$ & $2.317$ \\
        \hline
    \end{tabular}
    \caption{Lower bounds on $1/\alpha_T$ and the limiting ratio, rounded to three decimal places.}
    \label{tab:ratios}
\end{table}

Our result confirms the conjecture proposed by Jiang~\cite{corr/Jiang26} on the optimality of this algorithm. In addition, this partially answers Open Problem 2 in Chawla et al.~\cite{sagt/ChawlaGKM24} on how approximations decay for non-adaptive thresholds as matroids become more complex. The most surprising aspect of this result is that while nested constraints lead to the significant increase from $2$ to $2.179$, the marginal effect of having one more layer quickly diminishes, and even with unboundedly many layers, the competitive ratio remains very close to the ratio for two layers. In subsequent sections we will further elaborate on why achieving this tight analysis is challenging.

\paragraph{Order-oblivious Algorithm.} The original description of the algorithm needs to know the arrival order to compute the thresholds in advance. We further show that this assumption can be removed, by showing a general approximation-preserving reduction from known-order non-adaptive matroid OCRS to order-oblivious non-adaptive matroid prophet inequalities (Lemma~\ref{lem:oblivious-pi}). At a high level, using only the value distributions and the matroid, we simulate the algorithm for one particular arrival order to compute the thresholds. The matroid greedy theorem then shows that these thresholds retain the competitive ratio in every arrival order. To summarize, our main contributions culminate in the following theorem.

\begin{theorem}
\label{thm:main}
    The optimal competitive ratio for non-adaptive prophet inequalities on laminar matroids is $\approx 2.317$, and can be achieved by an order-oblivious non-adaptive algorithm.
\end{theorem}

\paragraph{Limitations of the Approach} While the Non-adaptive Greedy OCRS gives the optimal competitive ratio for laminar matroids, we show that it is not a one-size-fits-all solution to non-adaptive prophet inequalities: when applied to graphic matroids and knapsack constraints, it fails to achieve a bounded competitive ratio (Section~\ref{sec:limit}). 

\subsection{Proof Overview}
\label{sec:highlights}

For Non-adaptive Greedy OCRS to guarantee a fraction $\alpha$ of the prophet's expected value, it suffices to show that each arriving item still fits with probability at least $\alpha$. Consider an item in a local set of capacity $r$ under a global capacity $k$. When $r=1$, Jiang~\cite{corr/Jiang26} obtains the tight bound by considering two disjoint events: either an earlier item took the local slot, or the algorithm filled all $k$ global slots with outside items. When $r>1$, inside and outside items can together fill the global capacity while the local set still has room. If $V$ outside items have been accepted, they leave $\min\{r,k-V\}$ slots for local items. Thus each outside acceptance beyond the first $k-r$ reduces the number of local slots by one. Bounding the expected number of slots lost this way gives the tight ratio for arbitrary local capacities in Section~\ref{sec:truncated}. 

In a laminar matroid, an item can belong to many nested sets. When several of these sets are full at once, summing their probabilities of being full counts the same outcome several times. Instead, we ask how many slots they jointly leave for the smallest set. To answer this question, fix the earlier items that passed their thresholds. The arriving item is feasible exactly when adding it increases the maximum size of a feasible subset of these items. We can therefore test whether it is feasible by processing these items from the outermost set inward, with the items in the smallest set last. Each containing set then leaves a known number of slots for the smallest set, and the minimum of these numbers is the capacity available to it.

Suppose inductively that the algorithm attains its target on the earlier items. Its choice of thresholds then ensures that the expected number accepted in a set of capacity $r$ is at most $\alpha r$. If the smallest set were the only constraint, this would leave at least $(1-\alpha)r$ unused slots in expectation. Section~\ref{sec:reservation} shows that imposing all the containing constraints reduces this lower bound by at most $\alpha^2/(2(1-\alpha))$, regardless of how many sets contain the item. This yields a competitive ratio of $\approx 2.366$ for all laminar matroids.

\paragraph{The Tight Upper Bound.}
For $T\geq2$, the preceding bound already gives the tight guarantee $\alpha_T$ whenever $r\geq2$. It remains to consider $r=1$. In the order just described, greedy processes all earlier items outside each containing set before those inside it. It therefore accepts at most as many items in each set as in the original order. For a set of capacity $R$, the expected number accepted is thus at most $\alpha R$. Now include the arriving item. The number accepted in the set increases by one exactly when the item fits. Thus if the expected number accepted with the item included is at least $\alpha(R+1)$, the item fits with probability at least $\alpha$. It suffices to find one containing set for which this holds.

To find such a set, Section~\ref{sec:tight} first replaces the items between successive sets by independent Poisson counts. We choose their means so that this replacement can only decrease the expected number accepted in each containing set with the arriving item included. For the resulting chain, consider the ratio of this expected number to $R+1$ for each set of capacity $R$. There is a choice of means that makes all these ratios equal. For every other choice of means, some set attains at least this common ratio. Taking the worst chain with at most $T+1$ sets gives the guarantee $\alpha_T$.

\paragraph{The Matching Lower Bound.}
Jiang~\cite{corr/Jiang26} already gives the construction of the hard instance needed for the lower bound, but could not give a tight analysis of the instance. The hard instance consists of a single chain of nested sets $S_0\subset\cdots\subset S_t$. The innermost set $S_0$ has capacity $1$ and contains two items. The first has value $1$, and the second has value $n$ with probability $1/n$ and $0$ otherwise. For each $j=1,\ldots,t$, we form $S_j$ by adding $n^2$ items to $S_{j-1}$ and increasing its capacity by a small integer $k_j$. Each of the new items has value $v_j$ with probability $1/n$ and $0$ otherwise, independently, where $1>v_1>\cdots>v_t>0$. These layers arrive from the outermost to the innermost, followed by the two items of $S_0$ in the stated order. As $n\to\infty$, the prophet can take the better of the two inner items and fill the $k_j$ additional slots in every layer $j$ with items of value $v_j$, with probability tending to $1$.

The recursive analysis in Jiang~\cite{corr/Jiang26} essentially allows the algorithm to choose how many items to consider in each layer after seeing how much capacity remains. However, a non-adaptive algorithm must decide before any arrivals whether the item's positive value will meet its threshold. Section~\ref{sec:hardness} shows that for every choice of capacities along the chain, we can choose the outer item values so that the best fixed thresholds attain exactly the fraction of the prophet's value guaranteed by the upper bound on that chain in the limit.

\subsection{Related Work}

\paragraph{Prophet inequalities and applications.} Prophet inequalities have become a central tool in online stochastic optimization and Bayesian mechanism design. The connection to mechanism design was initiated by Hajiaghayi et al.~\cite{aaai/HajiaghayiKS07} and developed systematically through sequential posted pricing~\cite{stoc/ChawlaHMS10, focs/DuettingFKL17}. We do not attempt to provide an exhaustive survey of this broad literature, and refer the reader to the surveys of Lucier~\cite{sigecom/Lucier17} and Correa et al.~\cite{sigecom/CorreaFHOV18}.

\paragraph{Prophet inequalities beyond matroids.} Prophet inequalities have also been studied for other combinatorial structures beyond matroids, such as intersections of matroids~\cite{stoc/KleinbergW12}, matchoids~\cite{corr/abs-2609-20939}, graph matching~\cite{mor/GravinW23,sigecom/EzraFGT20}, and knapsack constraints~\cite{focs/DuettingFKL17,ior/JiangMZ25}. Arbitrary downward-closed constraints have been studied in~\cite{soda/BabaioffIK07,stoc/Rubinstein16,soda/RubinsteinS17,stoc/RubinsteinS26}, and recently Zhang~\cite{corr/abs-2611-16880} established the tight competitive ratio of $\Theta(\log^2 n/\log\log n)$.

\paragraph{Online contention resolution schemes (OCRS).} OCRS was originally proposed by Feldman et al.~\cite{soda/FeldmanSZ16,siamcomp/FeldmanSZ21} as a general framework to convert ex-ante feasible activation probabilities into online selections, and has wide applications in prophet inequalities, stochastic probing, and Bayesian mechanism design. Since then, OCRS has been widely studied in various settings: matroids~\cite{esa/LeeS18, itcs/DinevW24}, graph matching~\cite{sigecom/EzraFGT20, icalp/FuTWWZ21, sigecom/PollnerRSW22, soda/MacRuryMG23, sigecom/MaMN24, stoc/MacRuryM24, itcs/MaMZ26, corr/abs-2603-21532}, combinatorial auctions~\cite{wine/ChawlaRTT23, soda/0001CDHKR25, itcs/MaMZ26}, welfare maximization for divisible items~\cite{corr/abs-2607-11742}, etc. There is also growing interest in OCRS under other online arrival models, such as random-order~\cite{focs/Adamczyk018, soda/MacRuryMG23, stoc/MacRuryM24, siamcomp/Dughmi25} and preselected-order~\cite{icalp/Zhao25}. 

\subsection{Organization}

Section~\ref{sec:prelim} introduces the model and the Non-adaptive Greedy OCRS algorithm. Section~\ref{sec:truncated} shows how to handle local capacities greater than $1$ and obtains the optimal ratio for truncated partition matroids. Section~\ref{sec:reservation} extends the argument to a chain of nested constraints and gives a near-tight upper bound independent of the length of the chain. Section~\ref{sec:tight} sharpens the bound when the smallest set containing the arriving item has capacity $1$ and proves the tight upper bound for laminar matroids; the general reduction to order-oblivious thresholds appears in Section~\ref{sec:oblivious-pi}. Section~\ref{sec:lower} proves the matching lower bounds, derives the limiting competitive ratio, and identifies limitations of applying the same algorithm beyond laminar matroids.

\section{Preliminaries}
\label{sec:prelim}

\subsection{Matroid Prophet Inequalities}
\label{sec:mpi}

\begin{definition}[Matroid]
A matroid $M=(N,\mathcal I)$ consists of a ground set $N$ and a nonempty family of independent sets $\mathcal I\subseteq 2^N$ satisfying:
\begin{enumerate}
\item if $I\subseteq J$ and $J\in\mathcal I$, then $I\in\mathcal I$;
\item if $I,J\in\mathcal I$ and $|J|>|I|$, then there exists $j\in J\setminus I$ such that $I\cup\{j\}\in\mathcal I$.
\end{enumerate}
\end{definition}

A matroid prophet inequality instance is given by a matroid $M=([n],\mathcal I)$ and independent nonnegative random variables $X_1,\ldots,X_n$ with known distributions and finite means, where $X_i$ denotes the value of item $i$. The items arrive in order $1,2,\ldots,n$. When item $i$ arrives, the algorithm observes the realization of $X_i$ and must immediately and irrevocably decide whether to accept it, subject to the accepted set remaining independent in $M$.

\begin{definition}[Competitive ratio]
    Given an algorithm $\alg$, let $\E[\alg]$ denote the expected total value of accepted items, and $\E[\opt] = \E\left[\max_{I\in\mathcal{I}}\sum_{i\in I}X_i\right]$ denote the prophet's value, i.e. the expected value of the maximum independent set in hindsight. Then we say that $\alg$ has competitive ratio $\rho$ if for every instance, $\E[\opt]\leq \rho\cdot \E[\alg]$.
\end{definition}

\begin{definition}[Laminar matroid]
A family $\mathcal L\subseteq 2^N$ is laminar if for every $A,B\in\mathcal L$, either $A\cap B=\emptyset$, $A\subseteq B$, or $B\subseteq A$. A laminar matroid is specified by a laminar family $\mathcal L$ and nonnegative integer capacities $(r_S)_{S\in\mathcal L}$; a set $I\subseteq N$ is independent if $|I\cap S|\leq r_S$ for every $S\in\mathcal L$. For convenience, we assume that no constraint is redundant: for every $A,B\in\mathcal{L}$, if $A\subsetneq B$ then $r_A< r_B$.
\end{definition}

\begin{definition}[Truncated partition matroid]
A truncated partition matroid is the special case of a laminar matroid where the laminar family consists of a partition $\mathcal P$ of $N$ and the whole ground set $N$. Given local capacities $(r_B)_{B\in\mathcal P}$ and a global capacity $k$, a set $I\subseteq N$ is independent if $|I|\leq k$ and $|I\cap B|\leq r_B$ for every $B\in\mathcal P$. If every local capacity is $1$, we call it a truncated $R_1$-partition matroid.
\end{definition}

\subsection{Non-Adaptive Algorithms}
\label{sec:thresholds}

In this paper, we focus on non-adaptive algorithms for matroid prophet inequalities, which choose thresholds $T_1,\ldots,T_n$ before any value is realized. In the \emph{known-order} model, these thresholds may only depend on the distributions, the matroid, and the arrival order. In the \emph{order-oblivious} model, the thresholds may only depend on the distributions and the matroid, and the competitive ratio must hold for every arrival order. When item $i$ arrives, the algorithm accepts it if and only if $X_i\geq T_i$ and adding $i$ preserves independence of the set of accepted items.

For notational convenience, our algorithms are described for continuous distributions. Thus, for every item $i$ and every $q\in[0,1]$, there exists a threshold $\tau_i(q)$ such that $\Pr[X_i\geq \tau_i(q)]=q$. For discrete distributions with atoms, we can apply standard independent randomized tie-breaking at the threshold. In lower-bound proofs, it suffices to consider discrete distributions and deterministic thresholds. Indeed, any ex-ante random choice of thresholds (including randomness of tie-breaking) can be viewed as a distribution over deterministic threshold vectors. Thus, if every deterministic non-adaptive algorithm has competitive ratio at least $\rho$ on an instance, then so does every randomized non-adaptive algorithm.

\subsection{Ex-Ante Relaxation}
\label{sec:ex-ante}

For each item $i$, define its expected top-quantile value $\nu_i:[0,1]\to\mathbb R_{\ge0}$ by $\nu_i(q):=\E[X_i\cdot \mathbf 1\{X_i\ge \tau_i(q)\}]$.
The function $\nu_i$ is non-decreasing and concave, with $\nu_i(0)=0$.

The matroid polytope of a matroid $M=(N,\mathcal{I})$ is the convex hull of the indicator vectors of the independent sets of $M$, formally $P(M)=\mathrm{conv}(\{e_I\mid I\in \mathcal{I}\})$. The optimal value of the following relaxation is the \emph{ex-ante benchmark}, which upper bounds the expected value of the prophet:
\begin{equation}
\label{eq:exante_relaxation}
    \E[\opt]\le \max_{x\in P(M)}\sum_i \nu_i(x_i) ~.
\end{equation}
Indeed, suppose the prophet selects item $i$ with probability $x'_i$, then $x'\in P(M)$ and the expected value from $i$ is at most $\nu_i(x'_i)$.

Once $x\in P(M)$ is fixed, we may assume without loss of generality that $x_i>0$ for every item $i$. An item with $x_i=0$ contributes $\nu_i(0)=0$ to the objective, so we can safely ignore it by setting threshold $+\infty$. We therefore restrict the matroid to the items with positive $x_i$.

Fix an optimal solution $x$ to~\eqref{eq:exante_relaxation} and a target fraction $\alpha\in(0,1]$. Following Jiang~\cite{corr/Jiang26}, give each item $i$ a threshold $\tau_i(p_ix_i)$ for some $p_i\in[0,1]$ fixed in advance. Let $F_i$ be the probability that adding $i$ to the previously accepted items preserves independence. Thus the non-adaptive algorithm accepts $i$ with probability exactly $F_ip_ix_i$, and its expected contribution is $F_i\nu_i(p_ix_i)$. If we can choose $p_i$ such that $F_ip_i \geq \alpha$ for all $i\in[n]$, then the resulting algorithm is $1/\alpha$-competitive, since by concavity of $\nu$, we have
\[
    \E[\alg]=\sum_i F_i\nu_i(p_ix_i)\ge\sum_i F_ip_i\nu_i(x_i)\ge\alpha\sum_i\nu_i(x_i)\ge\alpha\E[\opt] ~.
\]

\subsection{Non-adaptive Greedy OCRS}
\label{sec:ocrs}

Consider a point $x \in P(M)$. Each item $i$ is independently \emph{active} with probability $x_i$. An online contention resolution scheme (OCRS) observes whether each arriving item is active and immediately decides whether to select it. Only active items may be selected, and the selected set must be independent in $M$. A scheme is $\alpha$-selectable if it selects each item $i$ with probability at least $\alpha x_i$~\cite{soda/FeldmanSZ16,siamcomp/FeldmanSZ21}.

Non-adaptive Greedy OCRS computes the coin probabilities $p_i$ sequentially in the known arrival order. We call item $i$ \emph{eligible} if it is active and its independent coin with success probability $p_i$ succeeds. When analyzing the arrival of item $i$, we write $E:=\{j\mid j\text{ is eligible and arrives before }i\}$. The algorithm accepts each eligible item if it is feasible. The $p_i$ are chosen such that each item is accepted exactly with probability $\min\{\alpha, F_i\}\cdot x_i$. The formal process is illustrated in Algorithm~\ref{alg:capped-ocrs}.

\begin{algorithm}
    \caption{Non-adaptive Greedy OCRS}
    \label{alg:capped-ocrs}
    \KwIn{A matroid $M$, a point $x \in P(M)$, an arrival order $\pi$, and a target $0 < \alpha \leq 1$.}
    Non-adaptive preprocessing:
    \ForEach{item $i$ in order $\pi$}{
        Compute the probability $F_i$ that $i$ is feasible after the algorithm processes the earlier items\;
        Set $p_i \gets \min\{1,\alpha/F_i\}$\;
    }
    Online Phase:
    \ForEach{active item $i$ as it arrives}{
        Flip an independent coin with success probability $p_i$\;
        Accept $i$ if the coin succeeds and adding $i$ preserves independence in $M$\;
    }
\end{algorithm}

Hence, for a target selectability $\alpha$, we need to ensure that $F_i\geq \alpha$ for every item $i$. Our goal is to find the largest $\alpha$ such that this holds. Once this is guaranteed, we have $F_ip_i\geq \alpha$ for every item $i$. Thus, by Section~\ref{sec:ex-ante}, an $\alpha$-selectable Non-adaptive Greedy OCRS implies a $1/\alpha$-competitive non-adaptive matroid prophet inequality.

\section{Tight Bound for Truncated Partition Matroids}
\label{sec:truncated}

Jiang~\cite{corr/Jiang26} proved that Algorithm~\ref{alg:capped-ocrs} leads to an optimal $\approx 2.179$-competitive non-adaptive prophet inequality on truncated partition matroids with local capacity $1$, and gave a matching lower bound. We show that the same competitive ratio holds for arbitrary local capacities. When the local capacity is greater than $1$, the global constraint can leave room for some, but not all, of the items that would fit locally. The proof counts how many local items the global constraint still allows after the earlier outside acceptances. This is also the quantity we will need when several nested constraints contain the arriving item.

\begin{theorem}
\label{thm:truncated}
    Algorithm~\ref{alg:capped-ocrs} is $\alpha_{\mathrm{tp}}$-selectable for truncated partition matroids, where
    \begin{equation}
        \label{eq:alpha-tp}
        \alpha_{\mathrm{tp}} = \left(\max_{0<r<1}\frac{2+r}{2r+(1-r)e^{-r/(1-r)}}\right)^{-1} ~.
    \end{equation}
    Hence this gives the optimal competitive ratio $1/\alpha_{\mathrm{tp}}\approx 2.179$ for non-adaptive prophet inequalities on truncated partition matroids.
\end{theorem}

Write $P_\lambda\sim\pois(\lambda)$. For nonnegative random variables $X,Y$, write $X\leq_{\cx}Y$ if $\E[\phi(X)]\leq\E[\phi(Y)]$ for every convex $\phi$ with finite expectations~\cite{SS07}. For an integer $h\geq 1$, let $\mu_h(\lambda):=\E[\min(P_\lambda,h)]$ and $g_h(\lambda):=\E[(P_\lambda-h)_+]$, so that $\mu_h(\lambda)+g_h(\lambda)=\lambda$. 

\begin{lemma}
\label{lem:rank}
    If $D$ is obtained from independent Bernoulli or Poisson counts by adding independent counts and capping at integers, then $D\leq_{\cx}P_{\E[D]}$.
\end{lemma}

\begin{lemma}
\label{lem:trunc-slack}
    For $\alpha = \alpha_{\mathrm{tp}}$ and positive integers $r,h$ satisfying $r \geq 2$ or $h \geq 3$,
    \[
        \frac{g_h(\alpha h)}{r} < 1-2\alpha ~.
    \]
\end{lemma}

The proofs of the two lemmas are deferred to Appendix~\ref{app:poisson-bounds}.

\begin{proofof}{Theorem~\ref{thm:truncated}}
    Fix a truncated partition matroid $M$ with partition $\mathcal P$, local capacities $(r_C)_{C\in\mathcal P}$, and global capacity $k$. Fix $x\in P(M)$ and run Algorithm~\ref{alg:capped-ocrs} with target $\alpha=\alpha_{\mathrm{tp}}$. We prove by induction on arrivals that $F_i\geq\alpha$ for every item $i$. Fix an arriving item $i$. By the inductive hypothesis, every earlier item $j<i$ was accepted with probability $\alpha x_j$. If $i$ is subject only to the global constraint, then the expected number of earlier acceptances is at most $\alpha k$, so by Markov's inequality, the global capacity is exhausted with probability at most $\alpha$, hence $F_i\geq 1-\alpha>\alpha$.

    Otherwise, let $B\in\mathcal P$ be the set containing $i$, with capacity $r:=r_B<k$, and set $h:=k-r\geq 1$. Let 
    \[
    a:=\sum_{j<i,\,j\in B}x_j~, \qquad o:=\sum_{j<i,\,j\notin B}x_j ~,
    \]
    and let $W$ and $V$ count the earlier acceptances inside and outside $B$, respectively. Since $x\in P(M)$, we have $a\leq r$, and $a+o\leq k$. By inductive hypothesis and linearity of expectations, we have $\E[W]=\alpha a$, $\E[V]=\alpha o$.
     
    Since $W\leq r$ and $W+V\leq k=r+h$, we always have $W+(V-h)_+\leq r$. Equality holds if and only if $W=r$ or $W<r,W+V=k$. These cases correspond to exhausting the local capacity of $B$ and exhausting the global capacity while $B$ still has room, respectively. Thus $i$ is infeasible if and only if 
    \[
    W+(V-h)_+=r ~.
    \]
     
    Next we upper bound $\E[(V-h)_+]$. For the set $E$ of eligible items arriving before $i$, let $D:=\sum_{C\neq B}\min\{|E\cap C|,r_C\}$ be the maximum number of items from $E\setminus B$ that can be selected subject only to the local capacities. Thus $V\leq D$. If $V<h$ then $W+V<k$, which means the global capacity is never reached and every item in $E\setminus B$ that fits in its local capacity is accepted, so $D=V$ in this case. Hence $\min(V,h)=\min(D,h)$ pathwise, and
    \begin{equation}
        \label{eq:trunc-account}
        V = \min(D,h)+(V-h)_+~.
    \end{equation}

    By Lemma~\ref{lem:rank}, $D\leq_{\cx}P_{\E[D]}$. Since $\min(\cdot,h)$ is concave, this implies
    \[
    \E[-\min(D,h)] \leq \E[-\min(P_{\E[D]},h)] \implies \E[\min(D,h)] \geq \E[\min(P_{\E[D]},h)]=\mu_h(\E[D]) ~.
    \]
    Since $\mu_h$ is nondecreasing, and $\E[D]\geq\E[V]=\alpha o$, we further have 
    \[
    \E[\min(D,h)]\geq\mu_h(\E[D])\geq\mu_h(\alpha o) ~.
    \]
    Taking expectations in~\eqref{eq:trunc-account} gives $\E[(V-h)_+]\leq\alpha o-\mu_h(\alpha o)=g_h(\alpha o)$. Then applying Markov's inequality gives
    \[
        F_i =1-\Pr[W+(V-h)_+ \geq r]\geq 1-\frac{\alpha a+g_h(\alpha o)}{r} ~.
    \]
    Finally, since $o\leq h+r-a$ and $g_h'(\lambda)=\Pr[P_\lambda\geq h]\in[0,1]$, we have that $\alpha a+g_h(\alpha(h+r-a))$ is maximized at $a=r$. Therefore
    \[
    F_i \geq 1-\alpha-\frac{g_h(\alpha h)}{r} ~.
    \]
    Whenever $r\geq 2$ or $h\geq 3$, applying Lemma~\ref{lem:trunc-slack} gives $F_i>1-\alpha-(1-2\alpha)=\alpha$.

    It remains to consider $r=1$ and $k\in\{2,3\}$ (otherwise $h=k-r \geq 3$ and has been covered). By our assumption that no constraint is redundant, every $C\neq B$ has $r_C\in\{1,2\}$. Consider simply dropping the cap on every $C$ with $r_C=2\geq k-1$, and let
    \[
    D':=\sum_{C\neq B,\,r_C=1}\ind_{\{|E\cap C|\geq 1\}}+\sum_{C\neq B,\,r_C=2}|E\cap C| ~.
    \]
    Then $D'\geq D$ and $\min(D',k-1)=\min(D,k-1)$. 
    Thus~\eqref{eq:trunc-account} gives $V=\min(D',k-1)+\ind_{\{V=k\}}$ with $\{V=k\}\subseteq\{D'\geq k\}$, which satisfies the condition of~\cite[Proof of Lemma~3.5]{corr/Jiang26} and hence the same argument in~\cite[Proof of Theorem~3.3]{corr/Jiang26} completes the proof that $F_i\geq \alpha$.
\end{proofof}

\section{A Near-Tight Upper Bound for Laminar Matroids}
\label{sec:reservation}

In truncated partition matroids, accepting $V$ items outside a local set of capacity $r$ left room for at most $\min\{r,k-V\}$ items from that set, where $k$ was the global capacity. In a laminar matroid, an arriving item must fit in every constrained set containing it, and these sets form a chain. We bound the capacity that these constraints jointly leave for the smallest set containing the item. This gives a competitive ratio close to optimal.

\begin{theorem}
\label{thm:simple}
    Algorithm~\ref{alg:capped-ocrs} is $(1-1/\sqrt{3})$-selectable on every laminar matroid. It gives a non-adaptive prophet inequality with competitive ratio $(3+\sqrt{3})/2 \approx 2.366$.
\end{theorem}

Fix a laminar matroid $M$, a point $x\in P(M)$, and an arriving item $i$. Let $E$ be the set of eligible items that arrive before $i$ in the given order, and write $\rk(U)$ for the maximum size of an independent subset of $U$. Greedy takes a basis of $E$, and adding $i$ if feasible gives a basis of $E\cup\{i\}$. Hence
\begin{equation}
    \label{eq:rank-increase}
    \ind_{\{i\text{ is feasible}\}}=\rk(E\cup\{i\})-\rk(E) ~.
\end{equation}

Once $E$ is fixed, its processing order does not affect the rank difference. To test feasibility, we can therefore process the eligible items outside the smallest constrained set containing $i$ first and count how much room they leave for it. Formally, let $S_0\subset S_1\subset\cdots\subset S_t$ be the chain of nested constraints that contains $i$, where $S_0$ is the smallest such set and has capacity $r$. Process $E\setminus S_t$ first, then the layers $E\cap(S_j\setminus S_{j-1})$ from $j=t$ down to $1$, and finally $E\cap S_0$. This order accepts $\rk(E\setminus S_j)$ items outside each $S_j$ and $\rk(E)$ in total. The set $A$ accepted in the original order has the same size and at most $\rk(E\setminus S_j)$ items outside $S_j$. Thus the number accepted in $S_j$ in the new order satisfies
\begin{equation}
    \label{eq:budget}
    \rk(E)-\rk(E\setminus S_j)\leq |A\cap S_j| ~.
\end{equation}
If each earlier item $e$ is accepted with probability $\alpha x_e$ in the original order, then $\E[|A\cap S_j|]\leq\alpha r_{S_j}$ since $\sum_{e\in S_j}x_e\leq r_{S_j}$.

After processing the outside layers in this order, let $V_j$ be the number of items accepted in $S_j\setminus S_0$, with $V_0=0$. Each $S_j$ leaves room for $r_{S_j}-V_j$ items from $S_0$. Thus the remaining capacity $C_0$ for $S_0$ satisfies
\[
    C_0=\min_{0\leq j\leq t}(r_{S_j}-V_j)=r-\max_{0\leq j\leq t}\bigl(V_j-(r_{S_j}-r)\bigr) ~.
\]
With a single global capacity $k$, the loss is $(V_1-(k-r))_+$. Section~\ref{sec:truncated} counts outside acceptances in the original arrival order. Here $V_1$ counts them when the outside items are processed first. The following lemma bounds $\E[C_0]$ for an arbitrary chain.

\begin{lemma}[Remaining capacity]
\label{lem:reservation}
    Let $S_0$ be a constrained set of capacity $r$, with chain of containing sets $S_0\subset\cdots\subset S_t$. Write $K_j:=r_{S_j}-r$. Process the earlier eligible items greedily from layer $t$ down to layer $1$. Let $w_j$ be the expected number accepted from $S_j\setminus S_{j-1}$ and $C_0$ the number of slots left for $S_0$, namely the minimum remaining capacity among $S_0,\ldots,S_t$. If $\sum_{u=1}^j w_u\leq c+\alpha K_j$ for every $1\leq j\leq t$, where $c\geq0$ and $0<\alpha<1$, then
    \begin{equation}
        \label{eq:reservation}
        \E[C_0] \geq r-c-\frac{\alpha^2}{2(1-\alpha)} ~.
    \end{equation}
\end{lemma}

To lower bound $\E[C_0]$, it suffices to upper bound $\E[r-C_0]=\E[\max_{0\leq j\leq t}(V_j-K_j)]$. In the proof, we upper bound this expectation by replacing the cumulative acceptances $V_j$ with sums of independent Poisson counts. The following lemma gives the bound for these counts.

\begin{lemma}
\label{lem:random-walk}
    Let $0=K_0\leq K_1\leq\cdots\leq K_t$ be integers and let $P_j\sim\pois(w_j)$ be independent. If $\sum_{u=1}^j w_u\leq c+\alpha K_j$ for every $1\leq j\leq t$, with $c\geq0$ and $0<\alpha<1$, then
    \[
        \E\left[\max_{0\leq j\leq t}\left(\sum_{u=1}^j P_u-K_j\right)\right]\leq c+\frac{\alpha^2}{2(1-\alpha)} ~.
    \]
\end{lemma}

The proof is deferred to Appendix~\ref{app:walk}.

\begin{proofof}{Lemma~\ref{lem:reservation}}
    Let $D_j$ be the maximum number of earlier eligible items from layer $j$ that satisfy the constraints within that layer. Recall that $V_t-V_j$ items were accepted outside $S_j$ in layers $j+1,\ldots,t$. We claim that
    \[
        V_t+C_0=\min_{0\leq j\leq t}\left(r_{S_j}+V_t-V_j\right)=\min_{0\leq j\leq t}\left(r_{S_j}+\sum_{u=j+1}^t D_u\right) ~.
    \]
    The first equality follows from the definition of $C_0$. For the second, $V_t-V_j\leq\sum_{u=j+1}^t D_u$ for every $j$. Take the largest $j$ attaining the first minimum. If greedy accepted fewer than $D_u$ items from some layer $u>j$, then some containing set $S_h$ with $h\geq u$ must have filled, since otherwise greedy takes a basis within layer $u$. This would give $r_{S_h}-V_h=0=C_0$, contradicting the choice of $j$. Thus equality holds at this $j$.

    The layer ranks are independent, and each is obtained by adding and capping counts of eligible items within its layer. With the other ranks fixed, the minimum is concave and nondecreasing in $D_j$, since each term is constant or has slope one. By Lemma~\ref{lem:rank}, replacing each $D_j$ in turn by an independent Poisson count of the same mean can only decrease the expected minimum. Since $w_j\leq\E[D_j]$, we may further reduce its mean to $w_j$. Let $P_j\sim\pois(w_j)$ be the resulting independent counts. Since $\E[V_t]=\sum_{u=1}^t w_u=\E[\sum_{u=1}^t P_u]$, we obtain
    \begin{align}
        \E[C_0] &= \E[V_t+C_0]-\E[V_t] \notag\\
        &\geq \E\left[\min_{0\leq j\leq t}\left(r_{S_j}+\sum_{u=j+1}^t P_u\right)-\sum_{u=1}^t P_u\right] \notag\\
        &= \E\left[\min_{0\leq j\leq t}\left(r+K_j-\sum_{u=1}^j P_u\right)\right] \notag\\
        &= r-\E\left[\max_{0\leq j\leq t}\left(\sum_{u=1}^j P_u-K_j\right)\right] ~. \label{eq:overflow}
    \end{align}
    Applying Lemma~\ref{lem:random-walk} gives~\eqref{eq:reservation}.
\end{proofof}

\begin{corollary}
\label{cor:reservation}
    Suppose each earlier item $e$ was accepted with probability $\alpha x_e$, where $0<\alpha<1$. For a constrained set $S_0$ of capacity $r$, let $C_0$ be the number of slots left for $S_0$ after processing the outside layers as in Lemma~\ref{lem:reservation}. The number of unused slots in $S_0$ satisfies
    \begin{equation}
        \label{eq:reservation-account}
        \E[(C_0-\rk(E\cap S_0))_+] \geq (1-\alpha)r-\frac{\alpha^2}{2(1-\alpha)} ~.
    \end{equation}
    If $S_0$ is the smallest constrained set containing $i$, then
    \begin{equation}
        \label{eq:simple-F}
        F_i \geq 1-\alpha-\frac{\alpha^2}{2r(1-\alpha)} ~.
    \end{equation}
\end{corollary}

\begin{proof}
    After processing the outside layers, greedy accepts $\min\{\rk(E\cap S_0),C_0\}$ items from $S_0$. Let $w_0$ be the expectation of this number. For each $0\leq j\leq t$, the expected number accepted in $S_j$ is $w_0+\sum_{u=1}^j w_u$. By~\eqref{eq:budget}, this is at most the expected number accepted in $S_j$ in the original order. Since each earlier item $e$ is accepted in that order with probability $\alpha x_e$ and $x\in P(M)$,
    \[
        w_0+\sum_{u=1}^j w_u\leq\E[|A\cap S_j|]\leq\alpha\sum_{e\in S_j}x_e\leq\alpha r_{S_j}=\alpha(r+K_j) ~.
    \]
    Taking $j=0$ gives $w_0\leq\alpha r$. Thus $c:=\alpha r-w_0\geq0$, and for each $j\geq1$ the same bound gives $\sum_{u=1}^j w_u\leq c+\alpha K_j$. Lemma~\ref{lem:reservation} now bounds the expected capacity left for $S_0$. Subtracting the expected number accepted from $S_0$ gives
    \begin{align*}
        \E[(C_0-\rk(E\cap S_0))_+] &= \E[C_0]-\E[\min\{\rk(E\cap S_0),C_0\}] \\
        &\geq r-(\alpha r-w_0)-\frac{\alpha^2}{2(1-\alpha)}-w_0 = (1-\alpha)r-\frac{\alpha^2}{2(1-\alpha)} ~.
    \end{align*}

    Suppose $S_0$ is the smallest constrained set containing $i$. Then $i$ fits precisely when at least one of the $C_0$ slots remains unused, since $S_0,\ldots,S_t$ are all the constraints containing $i$. By~\eqref{eq:rank-increase}, feasibility is the same in the original order, so $F_i=\Pr[C_0>\rk(E\cap S_0)]$. There are at most $r$ unused slots on this event and zero otherwise. Hence
    \[
        F_i\geq\frac{\E[(C_0-\rk(E\cap S_0))_+]}{r}\geq 1-\alpha-\frac{\alpha^2}{2r(1-\alpha)} ~. \qedhere
    \]
\end{proof}

\begin{proofof}{Theorem~\ref{thm:simple}}
    Run Algorithm~\ref{alg:capped-ocrs} with $\alpha=1-1/\sqrt{3}$. Suppose inductively that each earlier item $e$ was accepted with probability $\alpha x_e$. Then~\eqref{eq:simple-F} gives $F_i\geq1-\alpha-\frac{\alpha^2}{2(1-\alpha)}=\alpha$. 
\end{proofof}

If $S_0$ were the only constraint, at most $\alpha r$ earlier items would be accepted there in expectation, leaving at least $(1-\alpha)r$ unused slots. Corollary~\ref{cor:reservation} shows how much of this guarantee survives under nested constraints. A containing set $S_j$ leaves all $r$ slots available until more than $K_j=r_{S_j}-r$ items have been accepted in $S_j\setminus S_0$. The loss across the chain is therefore the largest of the differences $V_j-K_j$, including $V_0-K_0=0$. Lemma~\ref{lem:reservation} bounds the expectation of this maximum using Poisson counts. As Corollary~\ref{cor:reservation} shows, the lower bound on the expected number of unused slots decreases by at most $\alpha^2/(2(1-\alpha))$, independently of the number of containing sets.

In the bound on $F_i$, this correction is divided by $r$. For $T\geq2$ and $r\geq2$, the resulting bound already gives $F_i\geq\alpha_T$ at $\alpha=\alpha_T$, as we show in Section~\ref{sec:sharp}. For $r=1$, the number of unused slots is exactly the indicator that $i$ fits. To bound $F_i$ more sharply in this case, Section~\ref{sec:tight} keeps track of the number accepted in each containing set. Adding $i$ to the earlier eligible items increases each of these counts by the same indicator when we process the outside layers first. Since a set of capacity $R$ had at most $\alpha_T R$ acceptances in expectation before adding $i$, it suffices to find one such set with at least $\alpha_T(R+1)$ expected acceptances after adding $i$.

\section{The Tight Upper Bound}
\label{sec:tight}

\subsection{Feasibility Along a Chain}
\label{sec:poisson-comp}

Fix $x\in P(M)$ and an arriving item $i$ whose smallest containing set $S_0$ has capacity $1$. Suppose every earlier item $e$ was accepted with probability $\alpha x_e$. Write the sets containing $i$ as $S_0\subset\cdots\subset S_t$, with capacities $R_0,\ldots,R_t$. Here $E$ denotes the set of eligible items in $S_t$ that arrive before $i$, since items outside $S_t$ cannot affect its feasibility.

To count the acceptances after adjoining $i$ to $E$, we process the items from the outside inward as in~\eqref{eq:budget}. The expected number accepted in $S_j$ is
\begin{equation}
    \label{eq:H}
    H_j := \E[\rk(E\cup\{i\})-\rk(E\setminus S_j)],\qquad 0\leq j\leq t ~.
\end{equation}
In particular, $H_0$ is the probability that the items outside $S_0$ leave a slot for $S_0$. Let $A$ be the set accepted from $E$ in the original order. Adjoining $i$ leaves the outside rank unchanged, so~\eqref{eq:rank-increase} and~\eqref{eq:budget} give
\[
    H_j-F_i=\E[\rk(E)-\rk(E\setminus S_j)]\leq\E[|A\cap S_j|]\leq\alpha R_j ~.
\]
It follows that
\begin{equation}
    \label{eq:prefix-budget}
    F_i \geq H_j-\alpha R_j\qquad(0 \leq j \leq t) ~.
\end{equation}
To prove $F_i\geq\alpha$, it suffices to find one $j$ with $H_j\geq\alpha(R_j+1)$. In the augmented instance, $S_0$ contributes one acceptance whenever the items outside $S_0$ leave a slot, since $i$ is always present. We may therefore replace all its items by a single always-present item $b$ when computing the $H_j$.

We replace the items of $E$ in each layer $S_j\setminus S_{j-1}$ by an independent Poisson count of mean $\lambda_j$, subject only to $S_j$ and its containing sets. Write $H_j^{\mathrm P}(\boldsymbol\lambda)$ for the expected number accepted in $S_j$ in the same order with $b$ present. We seek one choice of means that gives $H_j^{\mathrm P}\leq H_j$ for every $j$, since we will choose the set giving the feasibility bound after the replacement. By~\eqref{eq:H}, it suffices to preserve the expected total rank and weakly increase the expected rank after each deletion.

\begin{proposition}
\label{prop:poissonization}
    Suppose that for every constrained set $A$ of capacity $r\geq 2$ within a layer, the expected rank of $E\cap A$ under the constraints within $A$ is at most $r/2$. Then there are Poisson means $\boldsymbol\lambda\in[0,\infty]^t$ such that
    \begin{equation}
        \label{eq:poisson-prefix-order}
        H_j^{\mathrm P}(\boldsymbol\lambda) \leq H_j \quad (0\leq j\leq t), \qquad H_t^{\mathrm P}(\boldsymbol\lambda)=H_t ~.
    \end{equation}
    An infinite mean fills the available capacity in its layer.
\end{proposition}
Section~\ref{sec:sharp} verifies the hypothesis on the expected ranks using~\eqref{eq:reservation-account}. The proof of the proposition appears in Section~\ref{sec:replacement-proof}.

\subsection{Poisson Counts on Nested Sets}
\label{sec:chain}

Consider a Poisson count in each layer of the chain with $R_0=1$. Let $k_j=R_j-R_{j-1}$ be the increase in capacity at layer $j$, so $R_j=1+\sum_{u=1}^j k_u$. Process the independent counts $P_j\sim\pois(\lambda_j)$ from the outermost layer inward. Starting with $C_t=R_t$ available slots, layer $j$ takes $\min(P_j,C_j)$ items. After these acceptances, the next set imposes its own capacity $R_{j-1}$, leaving
\begin{equation}
    \label{eq:chain}
    C_{j-1} = \min\{R_{j-1},(C_j-P_j)_+\} \qquad (j=t,\ldots,1) ~.
\end{equation}
Let $m_j:=\E[\min(P_j,C_j)]$ be the expected number accepted from layer $j$. The inner item $b$ is accepted with probability $s:=\Pr[C_0=1]$. Summing these contributions inside $S_j$ gives
\begin{equation}
    \label{eq:H-loads}
    H_j^{\mathrm P}(\boldsymbol\lambda) = s+\sum_{u=1}^j m_u \qquad (0\leq j\leq t) ~.
\end{equation}
The recursion depends only on the independent counts $\min(P_j,R_t)$, whose joint distribution on a finite set varies continuously with the means in $[0,\infty]^t$. At $\lambda_j=\infty$ the capped count equals $R_t$ with probability $1$, so the expected counts $m_j$, the survival probability $s$, and the quantities $H_j^{\mathrm P}$ are continuous on this domain.

We need one set $S_j$ with $H_j^{\mathrm P}\geq\alpha(R_j+1)$ for the means supplied by Proposition~\ref{prop:poissonization}. We compare these means with a choice on the same chain for which equality holds in every set. By~\eqref{eq:H-loads}, equality at $S_0$ requires $s=2\alpha$, and the difference between successive equalities gives $m_j=k_j\alpha$. For the increments $\mathbf k=(k_1,\ldots,k_t)$, the largest fraction for which all these contributions can meet their targets is
\begin{equation}
    \label{eq:beta}
    \beta_{\mathbf k} = \max_{\boldsymbol\lambda\in[0,\infty]^t}\min\left\{\frac{s}{2},\frac{m_1}{k_1},\ldots,\frac{m_t}{k_t}\right\} ~.
\end{equation}

\begin{lemma}[Equalization]
\label{lem:equalization}
    For each positive integer vector $\mathbf k$, there is a unique positive finite vector of Poisson means $\boldsymbol\lambda^*$ satisfying $s = 2\beta_{\mathbf k}$ and $m_j = k_j\beta_{\mathbf k}$ for every $j$.
\end{lemma}

The proof is deferred to Appendix~\ref{app:chain-bounds}.

For two choices of finite means, consider the set $S_j$ maximizing the difference between their cumulative means in layers $1,\ldots,j$. The following lemma shows that in this set the first choice gives at least as many expected acceptances as the second. Taking the equalizing means as the second choice gives the desired bound.

\begin{lemma}
\label{lem:shift-coupling}
    For fixed capacities and any two vectors of Poisson means $\tilde{\boldsymbol\lambda}\in[0,\infty]^t$ and $\boldsymbol\lambda\in[0,\infty)^t$, some $j\in\{0,\ldots,t\}$ satisfies
    \begin{equation}
        \label{eq:shift-dominance}
        H_j^{\mathrm P}(\tilde{\boldsymbol\lambda}) \geq H_j^{\mathrm P}(\boldsymbol\lambda) ~.
    \end{equation}
    In particular, for any $\tilde{\boldsymbol\lambda}\in[0,\infty]^t$ there is some $j$ with $H_j^{\mathrm P}(\tilde{\boldsymbol\lambda})\geq (R_j+1)\beta_{\mathbf k}$.
\end{lemma}

\begin{proof}
    First compute the expected number accepted in $S_j$ for any finite vector $\boldsymbol\lambda$. On a rate-one Poisson process $N$, set $y_w:=\sum_{u=1}^w\lambda_u$, with $y_0=0$. The increments $N(y_w)-N(y_{w-1})$ are independent and have the same distributions as the corresponding layer counts. Starting with $b$ at $S_0$, add the count in each layer and cap at $R_w$. The internal rank of $S_j$ is therefore $\min_{0\leq w\leq j}(R_w+N(y_j)-N(y_w))$. From the outside, expanding~\eqref{eq:chain} gives $C_j=(\min_{j\leq w\leq t}(R_w+N(y_j)-N(y_w)))_+$. Greedy accepts the smaller of the internal rank and $C_j$, so
    \begin{equation}
        \label{eq:Hj-pathwise}
        H_j^{\mathrm P}(\boldsymbol\lambda) = \E\left[\left(\min_{0\leq w\leq t}(R_w+N(y_j)-N(y_w))\right)_+\right] ~.
    \end{equation}

    For the two finite vectors let $\tilde y_w$ and $y_w$ denote the cumulative means. Choose $j$ maximizing $\tilde y_j-y_j$ and let $\delta:=\tilde y_j-y_j\geq0$, since the difference at $0$ is $0$. Shifting every $y_w$ by $\delta$ aligns the endpoints at $j$ and gives $\tilde y_w\leq y_w+\delta$ for every $w$. Hence on the same process,
    \[
        N(\tilde y_j)-N(\tilde y_w) \geq N(y_j+\delta)-N(y_w+\delta) \qquad (0\leq w\leq t) ~.
    \]
    Translating all endpoints by $\delta$ preserves the joint distribution of the increments. Taking the minimum and expectation in~\eqref{eq:Hj-pathwise} gives~\eqref{eq:shift-dominance}. If some coordinates of $\tilde{\boldsymbol\lambda}$ are infinite, take finite approximations and pass to a subsequence with the same maximizing index $j$. The inequality at this $j$ follows by continuity of $H_j^{\mathrm P}$.

    Now take $\boldsymbol\lambda=\boldsymbol\lambda^*$ from Lemma~\ref{lem:equalization}. By~\eqref{eq:H-loads}, $H_j^{\mathrm P}(\boldsymbol\lambda^*)=2\beta_{\mathbf k}+\sum_{u=1}^j k_u\beta_{\mathbf k}=(R_j+1)\beta_{\mathbf k}$, giving the second claim.
\end{proof}

Thus the equalizing means minimize $\max_{0\leq j\leq t} H_j^{\mathrm P}(\boldsymbol\lambda)/(R_j+1)$ on a fixed chain, and the minimum is $\beta_{\mathbf k}$. To obtain a guarantee for the whole class of laminar matroids in which each item belongs to at most $T+1$ constrained sets, take $\alpha_0=1/2$ and
\begin{equation}
    \label{eq:alpha-depth}
    \alpha_T=\inf_{\mathbf k\in\mathbb Z_{>0}^T}\beta_{\mathbf k}\qquad(T\geq1) ~.
\end{equation}
To compare chains of different lengths, delete the outermost layer of a chain of length $t\geq2$ and keep the counts in the remaining layers fixed. By~\eqref{eq:chain}, the remaining capacities, accepted counts, and survival probability can only increase. The minimum in~\eqref{eq:beta} also has one fewer term, so maximizing for the shorter chain gives $\beta_{(k_1,\ldots,k_{t-1})}\geq\beta_{(k_1,\ldots,k_t)}$ for $t\geq2$. Taking infima in~\eqref{eq:alpha-depth} yields $\alpha_t\geq\alpha_T$ whenever $1\leq t\leq T$.

\subsection{The Known-Order Guarantee}
\label{sec:sharp}

\begin{theorem}
\label{thm:upper}
    Let $M$ be a laminar matroid in which each item belongs to at most $T+1$ constrained sets, for some $T\geq 0$. For every $x\in P(M)$ and every known arrival order, Algorithm~\ref{alg:capped-ocrs} with target $\alpha_T$ selects each item $i$ with probability $\alpha_T x_i$.
\end{theorem}
The lower bound on $\alpha_T$ below keeps the competitive ratios bounded uniformly in $T$, and the upper bound will let us apply the unused-slot estimate~\eqref{eq:reservation-account} at the tight target.

\begin{lemma}
\label{lem:range}
    We have $\alpha_1=\alpha_{\mathrm{tp}}$. For $T\geq2$, $1-1/\sqrt{3}\leq\alpha_T<9/20$.
\end{lemma}

The proof appears in Appendix~\ref{app:chain-bounds}.

\begin{proofof}{Theorem~\ref{thm:upper}}
    Fix $x\in P(M)$ and run Algorithm~\ref{alg:capped-ocrs} in the given order with $\alpha=\alpha_T$. It suffices to prove $F_i\geq\alpha$, since then $p_i=\alpha/F_i$ and $i$ is accepted with probability $\alpha x_i$. Assume inductively that the earlier items have these acceptance probabilities. If $i$ belongs to no constrained set, it is always feasible.

    For $T=0$ there is at most one constraint containing $i$. The expected number of earlier acceptances in that set is at most $\alpha_0$ times its capacity, so Markov's inequality gives $F_i\geq1-\alpha_0=\alpha_0$. For $T=1$, each maximal constrained set forms a truncated partition matroid with its disjoint proper subsets and the remaining items as singletons. Items in other maximal sets have no effect on its feasibility probabilities, so the algorithm there uses the probabilities for its induced order. The claim follows from Theorem~\ref{thm:truncated} and $\alpha_1=\alpha_{\mathrm{tp}}$.

    Suppose $T\geq2$. Lemma~\ref{lem:range} gives $\alpha<9/20$, so $(1-\alpha)r-\frac{\alpha^2}{2(1-\alpha)}>\alpha r$ for $r\geq2$. If the smallest set containing $i$ has capacity $r\geq2$,~\eqref{eq:simple-F} therefore gives $F_i\geq\alpha$.

    It remains to consider a smallest containing set $S_0$ of capacity $1$. Let $t\leq T$ be the number of sets properly containing $S_0$. For $t=0$, the probability of an earlier acceptance in $S_0$ is at most $\alpha$, so $F_i\geq1-\alpha\geq\alpha$.

    For $t>0$, we verify the rank hypothesis of Proposition~\ref{prop:poissonization}. Let $B$ be a constrained set of capacity $r_B\geq2$ within a layer, and write $D_B:=\rk(E\cap B)$. Let $C_B$ be the number of slots left for $B$ after processing its outside layers as in Corollary~\ref{cor:reservation}. By~\eqref{eq:budget} and~\eqref{eq:reservation-account}, $\E[\min(D_B,C_B)]\leq\alpha r_B<\E[(C_B-D_B)_+]$. The internal rank $D_B$ and outside capacity $C_B$ are independent since they depend on disjoint sets of items. If $\E[D_B]\geq r_B/2$, then $\min(D_B,c)\geq cD_B/r_B$ for $0\leq c\leq r_B$ gives $\E[\min(D_B,C_B)\mid C_B=c]\geq c/2$. Averaging gives $\E[\min(D_B,C_B)]\geq\E[(C_B-D_B)_+]$, a contradiction.

    Proposition~\ref{prop:poissonization} therefore supplies means $\tilde{\boldsymbol\lambda}$ for the chain. For its increments $\mathbf k$, Lemma~\ref{lem:shift-coupling} gives an index $j$ such that
    \[
        H_j \geq H_j^{\mathrm P}(\tilde{\boldsymbol\lambda}) \geq (R_j+1)\beta_{\mathbf k} ~.
    \]
    Since $\beta_{\mathbf k}\geq\alpha_t\geq\alpha_T=\alpha$,~\eqref{eq:prefix-budget} gives $F_i\geq(R_j+1)\beta_{\mathbf k}-\alpha R_j\geq\alpha$. This completes the induction.
\end{proofof}

\subsection{Replacing the Layer Counts}
\label{sec:replacement-proof}

Suppose first that each earlier item $e$ has eligibility probability $x_ep_e<1$. Its eligibility indicator has the same distribution as $\min(1,P_{-\log(1-x_ep_e)})$. We may thus start with independent Poisson counts, each capped at $1$, and the original constraints within each layer. We remove one cap at a time, reducing the means in the affected subset to preserve the expected total rank $H_t$. By~\eqref{eq:H}, it suffices to show that this adjustment weakly increases the expected rank after every deletion of a set $S_j$.

The rank hypothesis of Proposition~\ref{prop:poissonization} gives the following property of the layer counts. A distribution function $F$ is log-concave if $F(h)^2\geq F(h-1)F(h+1)$ at every integer $h$.

\begin{lemma}
\label{lem:caps-order}
    Let $B$ be a constrained set within one layer, with independent Poisson counts subject to the constraints within $B$. For each constrained $A\subseteq B$, let $D_A$ be the maximum number of items that fit under the constraints within $A$. If $\E[D_A]\leq r_A/2$ for every such $A$ with $r_A\geq 2$, then $D_B$ has a log-concave distribution function.
\end{lemma}

Individual Poisson counts also have log-concave distribution functions. Under this condition, the next lemma compares the slots available to a subset or item before and after deletion.

\begin{lemma}[Available capacity after deleting $S_j$]
\label{lem:capacity-ratio}
    In each layer, suppose the independent counts contributed by its maximal constrained subsets and its remaining individual items have log-concave distribution functions. Omit one such subset or item in layer $a$. Let $K^+$ be the number of slots its containing sets leave for it after processing all other inputs, including $b$, and let $K^-$ be the corresponding number after deleting $S_j$, where $j<a$. Both capacities are measured before imposing the omitted input's own cap. For $T^\pm(h):=\Pr[K^\pm\geq h]$, the ratio $T^-(h)/T^+(h)$ is nondecreasing in $h\geq1$ wherever its denominator is positive.
\end{lemma}

The proofs of both lemmas are deferred to Appendix~\ref{app:layer-replacement}.

\begin{proofof}{Proposition~\ref{prop:poissonization}}
    Choose a maximal remaining constrained subset $B$ in layer $a$, of capacity $r$. Remove its cap and multiply the means in $B$ by $\theta\in[0,1]$, retaining the caps on its proper subsets. If $Z_\theta$ is the resulting contribution from $B$, its old contribution was $D:=\min(Z_1,r)$. Retaining each arrival in $B$ independently with probability $\theta$ realizes the scaled means on the same sample, so $Z_0=0$ and $Z_\theta\leq Z_1$. The expected total rank varies continuously with $\theta$, since it depends only on finitely many independent counts capped at $R_t$. Its values at $0$ and $1$ bracket $H_t$, so choose $\theta$ to preserve $H_t$, taking $\theta=1$ whenever possible.

    Fix $j<a$ and omit $B$. By Lemma~\ref{lem:caps-order}, the remaining constrained subsets contribute counts with log-concave distribution functions, so Lemma~\ref{lem:capacity-ratio} applies. Process the arrivals outside $B$ first. Their rank stays fixed when we replace $D$ by $Z_\theta$. A count $Z$ from $B$ then adds $\min(Z,K^\pm)$ to this rank, with expectation $\sum_{h\geq1}\Pr[Z\geq h]T^\pm(h)$ by independence. Thus for $\delta_h:=\Pr[Z_\theta\geq h]-\Pr[D\geq h]$, preservation of $H_t$ gives $\sum_hT^+(h)\delta_h=0$.

    Thinning gives $\delta_h\leq0$ for $h\leq r$, and the old cap gives $\delta_h\geq0$ for $h>r$. If $\theta=1$, then $Z_1\geq D$ and the expected rank after deletion can only increase. Otherwise removing the cap at the original means strictly increases the expected total rank, so $T^+(r+1)>0$. The ratio $T^-(h)/T^+(h)$ is nondecreasing by Lemma~\ref{lem:capacity-ratio}, so deletion gives relatively more weight to the gains above $r$. Comparing this ratio with its value at $r+1$ on each side of the sign change gives
    \[
        \sum_h T^-(h)\delta_h \geq \frac{T^-(r+1)}{T^+(r+1)}\sum_h T^+(h)\delta_h=0 ~,
    \]
    where any $h$ with $T^+(h)=0$ satisfies $h>r$ and contributes a nonnegative term on the left. Hence the expected rank after deleting $S_j$ can only increase. For $j\geq a$, deletion removes $B$ altogether, so the rank after deletion stays the same. By~\eqref{eq:H}, this choice of $\theta$ preserves $H_t$ and can only decrease $H_j$ for every $j$.

    By maximality of $B$, every surviving constraint within a layer is disjoint from $B$ or contained in it. Its means can only decrease, so the hypothesis on its expected internal rank still holds. Once all caps within the layers have been removed, each layer contributes a sum of independent Poisson counts. The counts in disjoint layers are independent, so their means give a single vector satisfying~\eqref{eq:poisson-prefix-order} for every $j$. Finally, approximate any eligibility probabilities equal to $1$ from below, preserving the rank bounds. The original expected ranks converge on the finite set of item subsets. Taking a convergent subsequence of replacement means in $[0,\infty]^t$ and using continuity of $H_j^{\mathrm P}$ from Section~\ref{sec:chain} gives the result.
\end{proofof}

\subsection{Order-Oblivious Thresholds}
\label{sec:oblivious-pi}

The thresholds obtained from Algorithm~\ref{alg:capped-ocrs} depend on the arrival order. We show how to choose thresholds using only the matroid and the value distributions while retaining the same competitive ratio in every order. The idea is to assign each item a weight so that the expected total weight accepted gives a lower bound on the algorithm's expected reward. We then compute the thresholds as if the items arrived in increasing order of weight. For any fixed set of items passing these thresholds, the matroid greedy theorem guarantees that every other order accepts at least as much total weight.

\begin{lemma}
\label{lem:oblivious-pi}
    Suppose that for every $x\in P(M)$ and every known arrival order, one can choose the probabilities $p_i$ in advance so that the online phase of Algorithm~\ref{alg:capped-ocrs} is $\alpha$-selectable. Then there exists an order-oblivious non-adaptive prophet inequality for $M$ with competitive ratio $1/\alpha$.
\end{lemma}

\begin{proof}
    Fix an optimal ex-ante solution $x$ in~\eqref{eq:exante_relaxation}. For each item $i$, let $v_i=\nu_i(x_i)/x_i$ be its expected value in the top $x_i$ fraction of its distribution. Let $\sigma$ be the order of nondecreasing $v_i$, and choose the probabilities $p_i$ for this order. Fix the thresholds $T_i=\tau_i(p_ix_i)$ and let $E$ be the set of items passing them. 

    For any arrival order $\pi$, write $\alg_\pi(E)$ for the set accepted greedily from $E$ and $F_i^\pi$ for the probability that $i$ is feasible when it arrives. Feasibility depends only on earlier values, and concavity of $\nu_i$ gives $\nu_i(p_ix_i)\geq p_i\nu_i(x_i)=p_ix_i v_i$. Hence
    \[
        \E\left[\sum_{i \in \alg_\pi(E)} X_i\right] = \sum_i F_i^\pi \nu_i(p_ix_i) \geq \sum_i F_i^\pi p_ix_i v_i = \E\left[\sum_{i \in \alg_\pi(E)} v_i\right] ~.
    \]
    On each realization of $E$, greedy acceptance takes a basis of $E$. By the matroid greedy theorem, $\alg_\sigma(E)$ is a minimum-weight basis for the weights $v_i$. Therefore on any arrival order $\pi$, $\alg_\pi(E)$ selects a basis with weakly larger weight, so
    \[
        \E\left[\sum_{i \in \alg_\pi(E)} v_i\right] \geq \E\left[\sum_{i \in \alg_\sigma(E)} v_i\right] \geq \alpha \sum_i x_i v_i = \alpha \sum_i \nu_i(x_i) \geq \alpha \E[\opt] ~. \qedhere
    \]
\end{proof}

\section{Matching Lower Bounds}
\label{sec:lower}

\subsection{The Lower-Bound Construction}
\label{sec:hardness}

Fix the capacity increments $\mathbf k$. We use the nested sets of Jiang~\cite[Appendix B.2]{corr/Jiang26} and choose the item values so that even the best non-adaptive thresholds attain only a $\beta_{\mathbf k}$ fraction of the prophet's expected value in the limit.

\begin{theorem}
\label{thm:hardness}
    For every positive integer vector $\mathbf k=(k_1,\ldots,k_t)$, there is a sequence of laminar instances with $t+1$ nested constraints on which the ratio of the prophet's expected value to the largest expected value attainable by non-adaptive thresholds tends to $1/\beta_{\mathbf k}$.
\end{theorem}

Let $n\geq2$ and set $\eps=1/n$. The innermost set $S_0$ has capacity $R_0=1$ and contains two items. The first has value $1$, and the second has value $1/\eps$ with probability $\eps$ and $0$ otherwise. For $1\leq j\leq t$, form $S_j$ by adding $n^2$ items to $S_{j-1}$ and increasing the capacity by $k_j$. Each item in this layer has value $v_j$ with probability $1/n$ and $0$ otherwise, with all values independent. We will choose $1>v_1>\cdots>v_t>0$. The layers arrive from $t$ down to $1$, followed by the two items of $S_0$ in the specified order.

Given a free slot, taking the first item of $S_0$ and waiting for the second both give expected value $1$. The better of the two inner items has value at least $1$, greater than every outer layer value. Hence greedy in decreasing value order takes it first, giving the prophet an expected contribution of $2-\eps$ on the pair. When each layer $j$ has at least $k_j$ positive items, greedy also fills the $k_j$ additional slots in each successive layer. The number of positive items in each layer has mean $n$ and variance at most $n$. With $t$ fixed, all layers have sufficiently many positives with probability tending to $1$. The total contribution from the layers is bounded by $R_t$, so the prophet's expected value tends to $2+\sum_j k_j v_j$.

Fix deterministic thresholds. By~\eqref{eq:rank-increase} and submodularity, an accepted positive item still increases the rank of the earlier items passing their thresholds after zero-valued items are removed. We may therefore raise thresholds admitting zero to exclude zero alone. Let $M_j$ be the number of items in layer $j$ whose thresholds admit the positive value $v_j$. Each $M_j$ is fixed before any remaining capacity is known. The number passing their thresholds in layer $j$ therefore has distribution $\operatorname{Bin}(M_j,1/n)$ with mean $M_j/n$, independently across layers.

In the limiting Poisson chain~\eqref{eq:chain}, taking the first inner item whenever a slot survives gives expected reward $s+\sum_j v_jm_j$. To express this reward in terms of the counts $H_j^{\mathrm P}$ from Section~\ref{sec:chain}, set $v_0=1$ and $v_{t+1}=0$. An acceptance in layer $u$ contributes to every $H_j^{\mathrm P}$ with $j\geq u$, so its coefficients $v_j-v_{j+1}$ sum to $v_u$. By~\eqref{eq:H-loads} and $R_j=1+\sum_{u=1}^j k_u$, the algorithm's reward and the prophet's limiting value satisfy
\begin{align*}
    s+\sum_{j=1}^t v_jm_j &= \sum_{j=0}^t (v_j-v_{j+1})H_j^{\mathrm P} ~,\\
    2+\sum_{j=1}^t v_jk_j &= \sum_{j=0}^t (v_j-v_{j+1})(R_j+1) ~.
\end{align*}
Let $m^*$ be the vector of expected counts at the equalizing means of Lemma~\ref{lem:equalization}. At these means every $H_j^{\mathrm P}$ equals $\beta_{\mathbf k}(R_j+1)$, so the reward is exactly a $\beta_{\mathbf k}$ fraction of the prophet's value. For the lower bound we must choose the values $v_j$ so that changing the means cannot increase the reward $s+\sum_j v_jm_j$.

For positive finite means, the expected counts $m=(m_1,\ldots,m_t)$ determine the means from the outside inward. Once the outer means fix the distribution of $C_j$, we have $\Pr[C_j>0]>0$ and $\E[\min(P_\lambda,C_j)]$ is strictly increasing in $\lambda$. Thus we may write the survival probability as $S(m)$. Holding the other expected counts fixed, a marginal increase in $m_j$ earns $v_j$ per unit and reduces the expected reward from the inner pair by $-\partial S/\partial m_j$ per unit. Choosing $v_j=-\partial S(m^*)/\partial m_j$ balances these changes at $m^*$. The following theorem shows that these values have the required order and that $m^*$ maximizes the reward.

\begin{theorem}
\label{thm:global-support}
    The set $\mathcal D$ of expected counts attainable at positive finite Poisson means is convex, and $S$ is concave on $\mathcal D$. At any $m\in\mathcal D$, the values $v_j=-\partial S(m)/\partial m_j$ satisfy
    \begin{equation}
        \label{eq:ordered-costs}
        1>v_1>v_2>\cdots>v_t>0 ~.
    \end{equation}
    For any choice of Poisson means in $[0,\infty]^t$ with expected counts $\tilde m$ and survival probability $s'$, we have
    \begin{equation}
        \label{eq:tangent}
        s'+\sum_{j=1}^t v_j\tilde m_j\leq S(m)+\sum_{j=1}^t v_j m_j ~.
    \end{equation}
\end{theorem}
The proof is deferred to Appendix~\ref{app:concavity}.

\begin{proofof}{Theorem~\ref{thm:hardness}}
    Choose $v_j=-\partial S(m^*)/\partial m_j$ at $m_j^*=k_j\beta_{\mathbf k}$. By~\eqref{eq:ordered-costs}, these values satisfy the ordering used in the prophet calculation above.

    For each $n$ take optimal deterministic thresholds, as in Section~\ref{sec:thresholds}. Along a sequence approaching the limit superior of their expected rewards, pass to a subsequence on which $M_j/n\to\lambda_j\in[0,\infty]$ for all $j$. For finite $\lambda_j$ the binomial count converges in distribution to $\pois(\lambda_j)$. For $\lambda_j=\infty$ it exceeds $R_t$ with probability tending to $1$, since its variance is at most its mean. By independence the counts capped at $R_t$ converge jointly on a finite set, so the expected counts and survival probability converge to $m_j$ and $s$ from Section~\ref{sec:chain}. Thus the limit superior of the expected reward is at most $s+\sum_jv_jm_j$. Applying~\eqref{eq:tangent} at $m^*$ gives
    \[
        s+\sum_jv_jm_j\leq 2\beta_{\mathbf k}+\sum_jv_jk_j\beta_{\mathbf k}=\beta_{\mathbf k}\left(2+\sum_jk_jv_j\right) ~.
    \]

    Conversely, for the finite equalizing means $\boldsymbol\lambda^*$, admit the positive value on $\lfloor n\lambda_j^*\rfloor$ items in each layer $j$, which is possible for all sufficiently large $n$. Take the first inner item whenever feasible. By the same convergence, the expected reward tends to $2\beta_{\mathbf k}+\sum_jv_jm_j^*$. The limiting prophet value is $2+\sum_jk_jv_j$, so the optimal competitive ratio tends to $1/\beta_{\mathbf k}$.
\end{proofof}

\subsection{The Limiting Ratio}
\label{sec:limiting-ratio}

Write $\widehat\alpha_n=\beta_{(1,\ldots,1)}$ for a chain of $n$ unit capacity increments. Splitting each increment $k_j$ into unit increments can change the length of the chain. The following comparison lets us compute the limiting ratio using only unit increments.

\begin{proposition}
\label{prop:unit-limit}
    If $K = \sum_{j = 1}^t k_j$, then $\beta_{\mathbf k} \geq \widehat\alpha_K$. Consequently,
    \begin{equation}
        \label{eq:limit}
        \lim_{T \to \infty}\alpha_T = \lim_{n \to \infty}\widehat\alpha_n =: \alpha_\infty ~.
    \end{equation}
\end{proposition}

\begin{proof}
    Take the equalizing means for $\mathbf k$ from Lemma~\ref{lem:equalization}. Split each increment $k_j$ into $k_j$ unit increments, give the outermost new layer the original count on the same realization, and leave the other new layers empty. By~\eqref{eq:chain}, passing the residual capacity through these empty layers caps it successively down to the original inner capacity $R_{j-1}$. The number passed inward therefore stays the same. The innermost slot survives with probability $2\beta_{\mathbf k}$ and all $k_j\beta_{\mathbf k}$ expected acceptances from layer $j$ occur at the outermost of its new layers.

    At an original layer boundary the expected count in the containing set is unchanged. At each intermediate index it still equals the count at the preceding boundary, since the intervening layers are empty. Thus for the means $\tilde{\boldsymbol\lambda}$ of the split chain,~\eqref{eq:H-loads} gives $H_h^{\mathrm P}(\tilde{\boldsymbol\lambda})\leq(h+2)\beta_{\mathbf k}$ for $0\leq h\leq K$. By Lemma~\ref{lem:shift-coupling}, some $h$ on this unit chain satisfies $H_h^{\mathrm P}(\tilde{\boldsymbol\lambda})\geq(h+2)\widehat\alpha_K$. Dividing by $h+2$ proves $\beta_{\mathbf k}\geq\widehat\alpha_K$.

    Deleting an outer unit increment can only increase the fraction by Section~\ref{sec:chain}, so $\widehat\alpha_n$ is nonincreasing. The comparison just proved gives $\inf_n\widehat\alpha_n\leq\alpha_T$, and choosing $T$ unit increments in~\eqref{eq:alpha-depth} gives $\alpha_T\leq\widehat\alpha_T$. Taking $T\to\infty$ proves~\eqref{eq:limit}.
\end{proof}

\begin{proofof}{Theorem~\ref{thm:main}}
    Theorem~\ref{thm:upper} gives known-order selectability $\alpha_T$, and Lemma~\ref{lem:oblivious-pi} gives order-oblivious thresholds of competitive ratio $1/\alpha_T$. For $T\geq1$, Theorem~\ref{thm:hardness} gives known-order lower bounds $1/\beta_{\mathbf k}$ for every vector of length $T$. Their supremum is $1/\alpha_T$ by~\eqref{eq:alpha-depth}. For $T=0$, the two items of $S_0$ alone give the classical rank-one lower bound of $2$.

    Every finite laminar instance has a finite maximum number of sets containing an item, and the lower bounds hold for arbitrarily large $T$. Thus the unrestricted optimal ratio is $\sup_T1/\alpha_T=1/\alpha_\infty$ by Proposition~\ref{prop:unit-limit}. Evaluating a chain of $100$ unit increments and bounding the error from truncating the chain at this length gives $1/\alpha_\infty\approx 2.317376$.\footnote{Details and code for computing the numerical competitive ratios can be found at \url{https://github.com/relyt871/Numeric-Optimization-of-Bounds-for-Laminar-Matroids}.}
\end{proofof}

\subsection{Limits of Non-adaptive Greedy OCRS}
\label{sec:limit}

For every $0<c\leq 1$, we give a graphic matroid instance and a knapsack instance on which no choice of coin probabilities makes Non-adaptive Greedy OCRS (Algorithm~\ref{alg:capped-ocrs}) $c$-selectable. Since only eligible items can be selected, $c$-selectability requires each item $i$ to be eligible with probability at least $cx_i$. In both examples below, satisfying this requirement for the earlier items makes the probability that the last item is feasible tend to $0$ as the number of earlier items grows.

\paragraph{Graphic Matroids.}
In a graphic matroid the items are the edges of a graph, and a set of edges is feasible if it contains no cycle. Consider a ``hat graph'' with a brim edge $e$ between two vertices $u$ and $v$, and $m$ other vertices. Each of these vertices forms a hat with two edges, one to $u$ and one to $v$. All hat edges arrive before $e$. Thus $e$ is feasible exactly when the previously accepted hat edges leave $u$ and $v$ disconnected.

Set $x_e=1$ and $x_f=1/2$ for every hat edge $f$. Taking $e$ and choosing one edge of each hat uniformly at random gives a spanning tree with these marginals. Each hat edge must be eligible with probability at least $c/2$, so by independence both edges of a given hat are eligible with probability at least $c^2/4$. After an eligible edge arrives, its endpoints are connected in the accepted forest, since greedy accepts it whenever they are disconnected. Thus two eligible edges in one hat connect $u$ to $v$, and $e$ can be feasible only if every hat has at least one ineligible edge. By independence across hats,
\[
    F_e \leq (1-c^2/4)^m\longrightarrow0\qquad(m \to \infty) ~.
\]
Therefore, for sufficiently large $m$, the selection probability of $e$ is less than $c=cx_e$.

\paragraph{Knapsack.}
Under a knapsack constraint, each item has a size, and a set of items is feasible if its total size is at most the capacity of the knapsack. Consider a knapsack of capacity $1$ with $N$ small items of size $1/N$ each and one large item of size $1$. All small items arrive before the large item. Thus the large item is feasible exactly when no small item has been accepted.

Set $x_i=1/2$ for every item. These marginals are feasible since we can choose either all small items or the large item alone, each with probability $1/2$. Each small item must be eligible with probability at least $c/2$. Since all small items fit together, every eligible small item is accepted. By independence, the probability that the large item is feasible is at most
\[
    (1-c/2)^N\longrightarrow0\qquad(N\to\infty) ~.
\]
For sufficiently large $N$, the selection probability of the large item is therefore less than the required $c/2$.

\section*{Acknowledgments}

\paragraph{AI Disclosure.}
The main results are obtained through extensive interaction between the author and GPT-5.6 Sol. The author supplied unpublished drafts, partial results and reflections produced when developing the previous work~\cite{corr/Jiang26}, and provided guidance on the direction of the proof.

Subsequently, the author used GPT-6 Astra, GPT-6.2 Astra, and Gemini 4 Neon to help simplify and improve the presentation of the proofs, polish the text, and generate code used to compute the exact competitive ratios.
All generated content has been reviewed, verified, and finalized by the author, who takes full responsibility for the content of the paper.

\bibliographystyle{alpha}
\bibliography{main}

\newpage
\appendix

\section{Poisson Bounds}
\label{app:poisson-bounds}

\subsection{Bounds for Capped Counts}
\label{app:capped-counts}

\begin{lemma}
\label{lem:capped-tail}
    Let $D$ be obtained from independent Bernoulli or Poisson counts by adding independent counts and capping at integer capacities. For every integer $h\geq1$,
    \begin{equation}
        \label{eq:size-bias-tail}
        \E[D\ind_{\{D\geq h\}}] \leq \E[D]\Pr[D\geq h-1] ~.
    \end{equation}
\end{lemma}

\begin{proofof}{Lemmas~\ref{lem:rank} and~\ref{lem:capped-tail}}
    For nonnegative integer-valued $X,Y$ of the same mean, $X\leq_{\cx}Y$ is equivalent to $\E[\min(X,h)]\geq\E[\min(Y,h)]$ for every integer $h\geq1$. Indeed, $(X-h)_+=X-\min(X,h)$, and every convex function on the nonnegative integers is an affine function plus a nonnegative combination of $(x-h)_+$. We prove both lemmas by induction on the construction of $D$.

    For a Bernoulli count $D$ of mean $p$, $\E[\min(D,h)]=p\geq\mu_h(p)$ for every $h\geq1$. In~\eqref{eq:size-bias-tail} the two sides equal $p$ at $h=1$, and the left side vanishes for $h>1$. For a Poisson count $D$ of mean $\lambda$, the convex-order comparison holds with equality, and the identity $k\Pr[D=k]=\lambda\Pr[D=k-1]$ gives equality in~\eqref{eq:size-bias-tail}.

    Suppose the claims hold for independent $X,Y$. Conditioning on one summand at a time, we may replace each summand by an independent Poisson count of the same mean in the convex-order comparison. Their sum is Poisson with mean $\E[X+Y]$. For the tail inequality, condition on $Y$ and apply~\eqref{eq:size-bias-tail} to $X$ at threshold $h-Y$ (the inequality is an equality at any nonpositive threshold). This gives $\E[X\ind_{\{X+Y\geq h\}}]\leq\E[X]\Pr[X+Y\geq h-1]$. Interchanging $X,Y$ and adding the inequalities proves the claim for their sum.

    Finally, suppose the claims hold for $D$ and let $Z:=\min(D,r)$. For $1\leq h\leq r$, $\E[\min(Z,h)]=\E[\min(D,h)]\geq\mu_h(\E[D])\geq\mu_h(\E[Z])$. For $h>r$, $\E[\min(Z,h)]=\E[Z]\geq\mu_h(\E[Z])$. This proves the convex-order bound for $Z$. For the tail inequality with $1\leq h\leq r$, we have $\{Z\geq h\}=\{D\geq h\}$ and $D-Z$ vanishes unless $D>r$. Hence
    \begin{align*}
        \E[Z\ind_{\{Z\geq h\}}] &= \E[D\ind_{\{D\geq h\}}]-\E[D-Z]\\
        &\leq \E[D]\Pr[D\geq h-1]-\E[D-Z]\leq\E[Z]\Pr[Z\geq h-1] ~.
    \end{align*}
    For $h>r$ the left side is zero.
\end{proofof}

\subsection{Truncated Partition Matroids}
\label{app:truncated}

\begin{proofof}{Lemma~\ref{lem:trunc-slack}}
    Let $\alpha=\alpha_{\mathrm{tp}}$ and first suppose $r\geq2$. For $P\sim\pois(\alpha h)$ and $k\geq h+1$, the ratio $\Pr[P=k+1]/\Pr[P=k]=\alpha h/(k+1)$ is at most $\alpha$. Summing over $k\geq h+j$ gives $\Pr[P\geq h+j+1]\leq\alpha\Pr[P\geq h+j]$ for $j\geq1$. Thus $g_h(\alpha h)=\sum_{j\geq1}\Pr[P\geq h+j]\leq\frac{\Pr[P\geq h+1]}{1-\alpha}$. Since $\alpha<1/2$ and $r\geq2$, we have $r(1-\alpha)>1$ and hence $g_h(\alpha h)/r<\Pr[P\geq h+1]$. To apply Jiang's bound, choose $\lambda'$ such that $\mu_{h+1}(\lambda')=\alpha h$. This capped mean increases continuously from $0$ to $h+1$, and $\mu_{h+1}(\alpha h)\leq\alpha h$, so $\lambda'\geq\alpha h$. Thus
    \[
        \frac{g_h(\alpha h)}{r} < \Pr[P_{\alpha h} \geq h+1] \leq \Pr[P_{\lambda'} \geq h+1] \leq 1-2\alpha ~,
    \]
    where the last inequality uses Jiang~\cite[Lemma~3.6]{corr/Jiang26} with $k=h+1$ and $a=1$.

    For $r=1$ and $h\geq3$, let $b=23/50$. Evaluating the objective in~\eqref{eq:alpha-tp} at $1/3$ gives $\alpha<b$. Comparing corresponding Poisson masses at means $bh$ and $4bh$ gives
    \[
        g_h(\alpha h) \leq g_h(bh) = \left(\frac{e^{3b}}{4}\right)^h\sum_{j \geq 1}\frac{j}{4^j}\Pr[P_{4bh} = h+j] \leq \frac{4}{9}\max_d\Pr[P_{4bh} = d] ~.
    \]
    Here $\sum_{j\geq 1}j/4^j=4/9$ and $e^{3b}<4$, since $\log 2>2(1/3+1/81)>3b/2$. The largest point probability of a Poisson variable is nonincreasing in its mean: adding an independent Poisson increment replaces each point probability by a weighted average of point probabilities of the original variable. Since $h\geq 3$ implies $4bh>5$, we obtain
    \[
        g_h(\alpha h) \leq \frac{4}{9}\max_d\Pr[P_5 = d] = \frac{4}{9}\frac{5^5}{5!e^5} < \frac{2}{25} = 1-2b < 1-2\alpha ~.
    \]
    The strict numerical inequality follows, for example, from $e > \sum_{j = 0}^5 1/j! = 163/60$.
\end{proofof}

\subsection{The Poisson Random-Walk Maximum}
\label{app:walk}

\begin{proofof}{Lemma~\ref{lem:random-walk}}
    Let $N$ be a rate-one Poisson process. Its increments over successive intervals of lengths $w_1,\ldots,w_t$ have the joint distribution of $P_1,\ldots,P_t$. On this process the $j$th prefix count is $N(\sum_{u=1}^j w_u)\leq N(c+\alpha K_j)$. Since the $K_j$ are nonnegative integers, the maximum in the lemma is at most
    \[
        N(c)+\sup_{k\in\mathbb Z_{\geq0}}\bigl(N(c+\alpha k)-N(c)-k\bigr) ~.
    \]
    The first count has mean $c$. For $j\geq1$, the increments $Z_j:=N(c+\alpha j)-N(c+\alpha(j-1))$ are independent $\pois(\alpha)$ counts.

    Let $W_{\max}:=\sup_{n\geq0}\sum_{j=1}^n(Z_j-1)$, including the empty sum at $n=0$. The moment-generating function of $Z_1-1$ is finite near $0$ with derivative $\alpha-1<0$ at $0$. Choose $\theta>0$ with $a=\E[e^{\theta(Z_1-1)}]<1$. By Markov's inequality and a sum over $n\geq1$, $\Pr[W_{\max}\geq x]\leq e^{-\theta x}\sum_{n\geq1}a^n$ for $x>0$. Hence $W_{\max}$ has finite second moment.

    Separating the first increment from the remaining walk gives $W_{\max}\overset d=(W_{\max}'+Z-1)_+$ for an independent copy $W_{\max}'$ of $W_{\max}$ and $Z\sim\pois(\alpha)$ independent of $W_{\max}'$. For a nonnegative integer $z$, $(z-1)_+=z-1+\ind_{\{z=0\}}$. Taking expectations and cancelling $\E[W_{\max}]=\E[W_{\max}']$ gives $\Pr[W_{\max}'+Z=0]=1-\alpha$. Using independence and $(z-1)_+^2=(z-1)^2-\ind_{\{z=0\}}$ now gives
    \[
        \E[W_{\max}^2] = \E[(W_{\max}'+Z-1)^2]-\Pr[W_{\max}'+Z = 0] = \E[W_{\max}^2]+2(\alpha-1)\E[W_{\max}]+\alpha^2 ~.
    \]
    Cancelling the second moments gives $\E[W_{\max}]=\frac{\alpha^2}{2(1-\alpha)}$. Adding $\E[N(c)]=c$ proves the bound.
\end{proofof}

\section{Proofs for the Tight Upper Bound}

\subsection{Equalizing the Expected Counts}
\label{app:chain-bounds}

\begin{proofof}{Lemma~\ref{lem:equalization}}
    By the continuity established in Section~\ref{sec:chain}, the objective in~\eqref{eq:beta} attains its maximum on the compact set $[0,\infty]^t$. Positive finite means give positive expected counts and a positive survival probability. A zero mean gives zero expected count in its layer, and an infinite mean fills the available capacity, leaving no slot for $S_0$. Hence every maximizing vector is interior.

    Take any means giving $m_j\geq bk_j$ and $s\geq2b$ for some $b>0$. Starting at layer $t$ and working inward, decrease each mean until $m_j=bk_j$. At layer $j$ the adjusted outer means fix the distribution of $C_j$, and reducing them can only have increased the capacity available there. Thus $\E[\min(P_\lambda,C_j)]$ increases from $0$ to $\E[C_j]$ in the limit. Its derivative is $\Pr[P_\lambda<C_j]>0$ at every finite mean, by the Poisson mass identity and $\Pr[C_j>0]>0$. The target is therefore attainable at a smaller or equal mean. This choice preserves the outer counts already fixed and can only increase survival.

    Apply this procedure at the maximal $b$. If $s>2b$ afterwards, we can increase $b$ slightly: at every layer the finite mean gives $bk_j<\E[C_j]$, and strict monotonicity and continuity give a continuously varying solution for the mean, successively from the outside inward. There are finitely many layers and survival is continuous in their means, so for a sufficiently small increase all the new targets are attainable and survival still exceeds twice the new $b$. This contradicts maximality. Hence $s=2b$. At this $b$, the same recursion uniquely determines the means satisfying all the equalities.
\end{proofof}

\begin{proofof}{Lemma~\ref{lem:range}}
    For a single increment $d$, the outer capacity is $K=d+1$. Since $0<d\alpha_{\mathrm{tp}}<K$, there is a unique mean $\lambda$ with $\mu_K(\lambda)=d\alpha_{\mathrm{tp}}$. At this mean $m_1=d\alpha_{\mathrm{tp}}$ and $s=\Pr[P_\lambda<K]$. Jiang~\cite[Lemma~3.6]{corr/Jiang26} with $a=1$ gives $\Pr[P_\lambda\geq K]\leq1-2\alpha_{\mathrm{tp}}$. Hence $s/2\geq\alpha_{\mathrm{tp}}$ and $\beta_{(d)}\geq\alpha_{\mathrm{tp}}$ for every $d$.

    For $d=1$ we have $K=2$ and the tail bound is tight~\cite[proof of Lemma~3.6, case $k=2$]{corr/Jiang26}, so both fractions equal $\alpha_{\mathrm{tp}}$. Increasing the mean decreases $s$ and decreasing it decreases $m_1$. Thus $\beta_{(1)}=\alpha_{\mathrm{tp}}$, and taking the infimum over $d$ gives $\alpha_1=\alpha_{\mathrm{tp}}$.

    For arbitrary increments, take the equalizing means at $b:=\beta_{\mathbf k}$. The proof of Lemma~\ref{lem:reservation} applies directly to this chain, since each layer count is already Poisson and the layers are independent. With $r=1$, $w_j=m_j=bk_j$, and $\alpha=b$, the prefix bounds hold with $c=0$. Since $\E[C_0]=s=2b$,~\eqref{eq:reservation} gives $2b\geq1-\frac{b^2}{2(1-b)}$. Solving for $0<b\leq1/2$ and taking the infimum over the increments gives $\alpha_T\geq1-1/\sqrt{3}$.

    For the strict upper bound take $k_1=k_2=1$ and let $a=9/20$. If $\beta_{(1,1)}\geq a$, equalization gives $s\geq2a$ and $\lambda_j\geq m_j\geq a$ for both layers. To preserve the innermost slot the layer counts must satisfy $P_1\leq1$ and $P_1+P_2\leq2$. This event decreases in both counts, so evaluating its probability at means $a,a$ gives
    \[
        2a \leq s \leq e^{-2a}\bigl((1+a)^2+a^2/2\bigr) < 2a ~,
    \]
    since the first six terms of the exponential series for $e^{2a}$ exceed $\bigl((1+a)^2+a^2/2\bigr)/(2a)$. We conclude $\beta_{(1,1)}<a$. By the outer-layer comparison in Section~\ref{sec:chain}, $\alpha_T\leq\alpha_2\leq\beta_{(1,1)}$ for $T\geq2$.
\end{proofof}

\subsection{Replacing the Layer Counts}
\label{app:layer-replacement}

For integer-valued $X,Y$ with distribution functions $F_X,F_Y$, the reversed hazard rate order~\cite{SS07} is defined by $X\geq_{\rh}Y$ if $F_X(v)F_Y(u)\geq F_X(u)F_Y(v)$ for all integers $u\leq v$.

\begin{lemma}[Adding an independent count]
\label{lem:rh-convolution}
    Let $X,Y,Z$ be integer-valued. Suppose $X\geq_{\rh}Y$ and $Z$ has a log-concave distribution function and is independent of each of $X$ and $Y$. Then $X+Z\geq_{\rh}Y+Z$. In particular, the sum of independent variables with log-concave distribution functions also has a log-concave distribution function.
\end{lemma}

\begin{proofof}{Lemma~\ref{lem:rh-convolution}}
    The first assertion follows from~\cite[Lemma~1.B.44]{SS07}. Indeed, the discrete reversed hazard rate of $Z$ at $h$ is $1-F_Z(h-1)/F_Z(h)$ whenever $F_Z(h)>0$, so log-concavity of $F_Z$ gives a decreasing reversed hazard rate. For the second assertion, log-concavity of $F_Y$ gives $Y+1\geq_{\rh}Y$. Adding the independent count $Z$ gives $(Y+Z)+1\geq_{\rh}Y+Z$, which is equivalent to log-concavity of $F_{Y+Z}$.
\end{proofof}

\begin{proofof}{Lemma~\ref{lem:caps-order}}
    Bernoulli counts have log-concave distribution functions, so the same holds for Poisson counts by Lemma~\ref{lem:rh-convolution} and the binomial limit. To compute the rank within each constrained set, we add the independent counts from its maximal proper constrained subsets and remaining items, then cap the sum at its capacity. Lemma~\ref{lem:rh-convolution} handles the addition. A cap of $0$ gives rank $0$. For $r\geq1$, let $D$ be the capped rank. Its distribution function $F_D$ equals $1$ from $r$ onward, so the only new inequality is at $r-1$. For $r=1$ it follows from $F_D(-1)=0$.

    For $r\geq2$, taking $h=r$ in~\eqref{eq:size-bias-tail} and using $\E[D]\leq r/2$ gives $r\Pr[D=r]\leq \frac{r}{2}\bigl(\Pr[D=r-1]+\Pr[D=r]\bigr)$. Hence $\Pr[D=r-1]\geq\Pr[D=r]$, so
    \[
        F_D(r-1)^2-F_D(r-2)=\Pr[D=r-1]F_D(r-1)-\Pr[D=r]F_D(r-2)\geq0 ~. \qedhere
    \]
\end{proofof}

\begin{proofof}{Lemma~\ref{lem:capacity-ratio}}
    Let $X^+$ and $X^-$ be the internal ranks of $S_{a-1}$ with $b$ present and with the items of $S_j$ deleted, respectively. Start at $S_j$, where the full instance has nonnegative rank and deletion gives rank $0$. Thus the full rank dominates the deleted rank in the reversed hazard rate order at $S_j$. At each successive set we add the same independent layer count in both cases, preserving the reversed hazard rate order by Lemma~\ref{lem:rh-convolution}. For any $X\geq_{\rh}Y$, capping both variables at $r$ preserves the order. Their capped distribution functions agree with the original ones below $r$ and both equal $1$ from $r$ onward. For $u<r\leq v$, the required comparison is $F_X(u)\leq F_Y(u)$, which follows by sending the upper argument to infinity in the definition of $X\geq_{\rh}Y$. Thus $X^+\geq_{\rh}X^-$.

    To account for layers outside $S_a$, let $D_u$ be the rank contributed by layer $u>a$. Starting with $L_t=0$, set $L_{u-1}=(L_u+D_u-(R_u-R_{u-1}))_+$ for $u=t,\ldots,a+1$. By~\eqref{eq:chain}, $(R_u-L_u)_+$ slots remain upon reaching $S_u$. Each $D_u$ has a log-concave distribution function by independent addition, and it is independent of $L_u$. Adding it, shifting the sum, and taking the positive part preserve log-concavity of the distribution function, so $L_a$ has this property as well.

    Let $W$ be the sum of the counts in layer $a$ excluding the omitted subset or item. For either choice of sign, $X^\pm$, $W$, and $L_a$ depend on disjoint collections of independent counts and are independent. Deleting $S_j$ changes only the inner rank from $X^+$ to $X^-$. In either case the omitted input has at least $h\geq1$ slots available exactly when the other inputs leave that much room in $S_a$, so
    \begin{equation}
        \label{eq:available-tails}
        T^\pm(h) = \Pr[X^\pm+W+L_a \leq R_a-h] ~.
    \end{equation}
    By Lemma~\ref{lem:rh-convolution}, adding $W+L_a$ preserves the reversed hazard rate order between $X^+$ and $X^-$. Hence the ratio of the two distribution functions in~\eqref{eq:available-tails}, with the full instance in the numerator, is nondecreasing in their argument. Taking the reciprocal and evaluating at $R_a-h$ gives the claimed monotonicity in $h$.
\end{proofof}

\section{Concavity in the Accepted Counts}
\label{app:concavity}

\begin{proofof}{Theorem~\ref{thm:global-support}}
To characterize the attainable expected counts we will remove layer $1$ and consider the shorter chain, which leaves up to $R_1$ slots available there. We therefore allow any integer innermost capacity $1\leq q<R_1$. Set $R_0=q$ in~\eqref{eq:chain} and write $S_q(m):=\E[C_0]$ for the expected remaining capacity. In particular, $S_1(m)=S(m)$ is the survival probability.

\paragraph{The Value of One Slot.}
Fix positive finite means. Give each slot remaining at the end value $1$ and each acceptance in layer $j$ value $v_j$. We choose the values $v_j$ so that the expected reward $\Phi:=S_q(m)+\sum_j v_jm_j$ has zero derivative in every mean at this point. We will use this condition to identify $v_j$ with $-\partial S_q/\partial m_j$. Let $A_j(c)$ be the expected reward from layers $j$ down to $1$ and the remaining slots, starting with $c$ slots in layer $j$. With no further arrivals $A_0(c)=c$ for $0\leq c\leq q$. Adding the current reward to the expected continuation gives
\[
    A_j(c) = v_j\E[\min(P_j,c)]+\E\bigl[A_{j-1}(\min\{R_{j-1},(c-P_j)_+\})\bigr] ~.
\]
The expected value of the $c$th slot is $d_j(c):=A_j(c)-A_j(c-1)$ for $1\leq c\leq R_j$. Differentiating the Poisson series gives $\partial_\lambda\E[f(P_\lambda)]=\E[f(P_\lambda+1)-f(P_\lambda)]$ for bounded $f$. To compute the derivative in layer $j$, consider the extra arrival first. With $c>0$ slots it earns $v_j$ and leaves $c-1$ slots for the ordinary process, so $\partial_{\lambda_j}A_j(c)=v_j+A_j(c-1)-A_j(c)=v_j-d_j(c)$. At $c=0$ the derivative vanishes, and we set $d_j(0)=v_j$ for the same formula.

To compute the derivative of $\Phi=A_t(R_t)$ in $\lambda_j$ with the values held fixed, we may insert the extra arrival last in layer $j$, since all arrivals there have the same value. It is then accepted precisely when $P_j<C_j$. If $C_j-P_j=h$ with $1\leq h\leq R_{j-1}$, the next layer loses its $h$th slot, of expected value $d_{j-1}(h)$. If $h>R_{j-1}$, it still receives its full capacity. Equating the gain from the extra acceptance to the expected loss gives
\begin{equation}
    \label{eq:slot-prices}
    v_j\Pr[P_j < C_j] = \sum_{h = 1}^{R_{j-1}}d_{j-1}(h)\Pr[C_j-P_j = h],\qquad 1 \leq j \leq t ~.
\end{equation}
The right side uses only rewards already chosen in inner layers. Since all outer counts and $P_j$ vanish together with positive probability, $\Pr[P_j<C_j]>0$, and~\eqref{eq:slot-prices} determines $v_1,\ldots,v_t$ in order. For $v_1$, the numerator is $\Pr[1\leq C_1-P_1\leq q]$ since $d_0(h)=1$. If no items arrive in the outer layers we have $C_1=R_1$. The outcome $P_1=R_1-1$ contributes to the numerator, whereas $P_1=0$ contributes only to the denominator since $R_1>q$. Both have positive probability, so $0<v_1<1$.

Suppose the rewards through layer $j$ are positive. A further slot can only increase the number accepted there or the capacity passed inward, and it earns $v_j$ on the positive-probability event $P_j\geq c$. Hence $d_j(c)>0$ for $1\leq c\leq R_j$. With $C_{j+1}=R_{j+1}$ and $P_{j+1}=R_{j+1}-1$, the term involving $d_j(1)$ in~\eqref{eq:slot-prices} is positive, so $v_{j+1}>0$.

The expected count $m_j$ depends only on $\lambda_j,\ldots,\lambda_t$, with $\partial m_j/\partial\lambda_j=\Pr[P_j<C_j]>0$. Thus the matrix of derivatives is triangular with positive diagonal. The means are locally differentiable functions of the counts, so by the chain rule stationarity of $\Phi$ in the means gives $v_j=-\partial S_q/\partial m_j$.

To compare adjacent layer values, write $y_j:=\sum_{u=1}^j\lambda_u$ for the cumulative means, with $y_0=0$. Since $\lambda_j=y_j-y_{j-1}$, increasing $y_j$ while fixing the other cumulative means moves mean from layer $j+1$ to layer $j$ for $j<t$. At $j=t$ only $\lambda_t$ increases.

For $j<t$, let $U_j:=(C_{j+1}-P_{j+1})_+$ be the number of free slots just before imposing the capacity $R_j$. Comparing one extra arrival in layer $j$ with one in layer $j+1$ gives
\begin{equation}
    \label{eq:adjacent-gradient}
    \partial_{y_j}\Phi = (v_j-v_{j+1})\Pr[U_j\geq1]-d_j(R_j)\Pr[U_j>R_j] \qquad (j<t) ~.
\end{equation}
Indeed, insert the extra arrival last in layer $j+1$ or first in layer $j$. In either case it earns the value of its layer when $U_j\geq1$. For $1\leq U_j\leq R_j$ both insertions leave $U_j-1$ slots for the original arrivals in layer $j$. For $U_j>R_j$ the outer insertion leaves $R_j$ slots and the inner insertion leaves $R_j-1$, costing $d_j(R_j)$. Since $R_{j+1}>R_j$, the event of no arrivals in layers $j+1,\ldots,t$ gives $\Pr[U_j>R_j]>0$. At the chosen means, $\partial_{y_j}\Phi=0$ and $d_j(R_j)>0$, so~\eqref{eq:adjacent-gradient} gives $v_j>v_{j+1}$ for $j<t$. Together with $v_1<1$ and $v_t>0$, this proves~\eqref{eq:ordered-costs}. At the outermost layer, the derivative calculated above gives $\partial_{y_t}\Phi=\partial_{\lambda_t}A_t(R_t)=v_t-d_t(R_t)$.

\paragraph{Capacity Tail Probabilities.}
To differentiate~\eqref{eq:adjacent-gradient} again we need to compare the relative changes in $\Pr[U_j\geq1]$ and $\Pr[U_j>R_j]$ as an outer cumulative mean increases. For any sequence of subtractions and caps in~\eqref{eq:chain}, let $L_h(c)$ be the probability of ending with at least $h$ slots from a starting capacity $c$. If $b\geq1$ is an integer and $0\leq C\leq b$ is a random starting capacity independent of the Poisson inputs in these steps, then
\begin{equation}
    \label{eq:ordered-tail-loss}
    \frac{L_h(b)-L_h(b-1)}{\E[L_h(C)]}\quad\text{is nondecreasing in $h$ wherever its denominator is positive.}
\end{equation}
For one Poisson count $P$, subtracting it from capacity $c$ gives $d$ with probability $\Pr[P=c-d]$. For $c<c'$ and $d<d'$, log-concavity and the interval support of the Poisson masses give
\[
    \Pr[P=c-d]\Pr[P=c'-d'] \geq \Pr[P=c-d']\Pr[P=c'-d] ~.
\]
Thus the ordered two-by-two minors of this transition matrix are nonnegative. Capping the result above or below merges consecutive columns and preserves these inequalities by summing the minors, taking limits for infinite sums. Multiplication preserves the inequalities by the two-row Cauchy--Binet formula. Finally the tail matrix $(\ind_{\{d\geq h\}})_{d,h}$ has the same property, so the product giving the tail probabilities $L_h(c)$ also has nonnegative ordered minors.

In particular, for $c\leq b$ and $h<h'$ we have $L_h(c)L_{h'}(b)\geq L_{h'}(c)L_h(b)$. Thus $L_h(c)/L_h(b)$ is nonincreasing in $h$ on its support. The ratio in~\eqref{eq:ordered-tail-loss} is the product of $1-L_h(b-1)/L_h(b)$ and $1/\E[L_h(C)/L_h(b)]$, both nonnegative and nondecreasing. This includes the identity transition when the sequence of steps is empty.

Fix $k<\ell$. Let $L_h(c)$ refer to the steps from the start of layer $\ell$ through the subtraction in layer $k+1$, before imposing the cap $R_k$. Then $\Pr[U_k\geq h]=\E[L_h(C_\ell)]$. For $\ell<t$, moving mean from layer $\ell+1$ to layer $\ell$ gives
\begin{equation}
    \label{eq:tail-shift}
    \partial_{y_\ell}\Pr[U_k\geq h] = -\Pr[U_\ell>R_\ell]\bigl(L_h(R_\ell)-L_h(R_\ell-1)\bigr) ~.
\end{equation}
Indeed, the two insertions leave different capacities only when $U_\ell>R_\ell$. On that event the outer insertion leaves $R_\ell$ slots and the inner insertion leaves $R_\ell-1$ before the original arrivals in layer $\ell$. The subsequent inputs are independent of this event. For $\ell=t$ only the inner insertion is needed, and it reduces the starting capacity from $R_t$ to $R_t-1$ with probability $1$. Thus~\eqref{eq:tail-shift} holds at $\ell=t$ with coefficient $1$ in place of the outer tail probability. Dividing the negative derivative by $\Pr[U_k\geq h]$ and applying~\eqref{eq:ordered-tail-loss} shows that $-\partial_{y_\ell}\log\Pr[U_k\geq h]$ is nondecreasing in $h$ wherever the tail is positive.

\paragraph{Concavity.}
Fix the layer values at their choices in~\eqref{eq:slot-prices} for the given interior point. Write $\Phi_{k\ell}:=\partial_{y_\ell}\partial_{y_k}\Phi$ for the entries of the symmetric Hessian $\nabla_y^2\Phi$ at this point. We first show that its off-diagonal entries are nonnegative and its row sums are nonpositive.

For $k<\ell$, the value $d_k(R_k)$ depends only on the means in layers $1,\ldots,k$ and hence is constant as $y_\ell$ varies. Differentiating~\eqref{eq:adjacent-gradient} and using $(v_k-v_{k+1})\Pr[U_k\geq1]=d_k(R_k)\Pr[U_k>R_k]$ at the chosen point gives
\[
    \Phi_{k\ell} = (v_k-v_{k+1})\Pr[U_k\geq1]\,\partial_{y_\ell}\log\!\left(\frac{\Pr[U_k\geq1]}{\Pr[U_k>R_k]}\right) \geq 0 ~.
\]
Both tails are positive, and the inequality follows by comparing their logarithmic derivatives at $h=1$ and $h=R_k+1$.

For the row sums, the coordinate derivatives telescope to $\sum_\ell\partial_{y_\ell}=\partial_{\lambda_1}$. For $k<t$, both tails of $U_k$ depend only on the outer means. Thus~\eqref{eq:adjacent-gradient} gives $\sum_\ell\Phi_{k\ell}=-\Pr[U_k>R_k]\partial_{\lambda_1}d_k(R_k)$. At $k=t$, differentiating $\partial_{y_t}\Phi=v_t-d_t(R_t)$ gives $\sum_\ell\Phi_{t\ell}=-\partial_{\lambda_1}d_t(R_t)$. It remains to show that $\partial_{\lambda_1}d_k(R_k)\geq0$.

The $h$th slot in layer $1$ earns $v_1$ if $P_1\geq h$, earns $1$ at the terminal set if $h-q\leq P_1<h$, and otherwise has value $0$ since the terminal capacity is already full. Using $d_1(0)=v_1$ gives
\[
    \delta_h := d_1(h-1)-d_1(h) = \Pr[P_1=h-q-1]-(1-v_1)\Pr[P_1=h-1],\qquad 1\leq h\leq R_1 ~.
\]
For $h\leq q$ the first probability vanishes. For $h>q$ the ratio of the first probability to $\Pr[P_1=h-1]$ is $(h-1)\cdots(h-q)/\lambda_1^q$, which increases with $h$. Thus the signs of $\delta_h$ can change only from negative to positive. Since $v_1-d_1(c)=\sum_{h=1}^c\delta_h$, averaging the derivative at $C_1$ and using stationarity in $\lambda_1$ gives $\sum_h\delta_h\Pr[C_1\geq h]=0$.

For the derivative of $d_k(R_k)$, start at layer $k$ with either $R_k$ or $R_k-1$ slots and stop just before processing layer $1$. Let $L_h(c)$ be the probability of reaching this point with at least $h$ slots from starting capacity $c$. Only the expected reward from layer $1$ onward varies with $\lambda_1$. At capacity $c'$ its derivative is $v_1-d_1(c')=\sum_{h=1}^{c'}\delta_h$. Subtracting the derivatives for the two starting capacities gives
\[
    \partial_{\lambda_1}d_k(R_k) = \sum_{h = 1}^{R_1}\delta_h\bigl(L_h(R_k)-L_h(R_k-1)\bigr) \geq 0 ~.
\]
To see the sign, recall $\Pr[C_1\geq h]=\E[L_h(C_k)]$. The displayed sum multiplies each term of $\sum_h\delta_h\Pr[C_1\geq h]=0$ by the corresponding ratio in~\eqref{eq:ordered-tail-loss}. These ratios are nondecreasing in $h$, so every positive term receives at least as much weight as any negative term.

For every $z \in \R^t$,
\[
    -z^\top(\nabla_y^2\Phi)z = \sum_k\left(-\sum_\ell\Phi_{k\ell}\right)z_k^2+\sum_{k<\ell}\Phi_{k\ell}(z_k-z_\ell)^2 \geq 0 ~,
\]
where the inequality follows from the signs of the row sums and the off-diagonal entries.

The gradient of $S_q(m)+\sum_jv_jm_j$ with respect to $m$ vanishes at the chosen point. The second-derivative chain rule therefore gives
\[
    \nabla_y^2\Phi = \left(\frac{\partial m}{\partial y}\right)^\top(\nabla_m^2 S_q)\left(\frac{\partial m}{\partial y}\right) ~.
\]
The triangular change from means to counts and the change to cumulative means are both locally invertible. Hence $\nabla_m^2 S_q$ is negative semidefinite at every interior attainable count vector.

\paragraph{Convexity of the Domain.}
It remains to show that the attainable domain is convex, so the Hessian bound gives concavity along every line segment in the domain. We prove convexity of the domain and concavity of $S_q$ by induction on the number of layers, for every $1\leq q<R_1$. With one layer, positive finite means give the interval $(0,R_1)$, on which the second derivative is nonpositive.

For more layers, fix attainable outer counts $m_2,\ldots,m_t$. By induction their domain is convex. On the shorter chain with innermost capacity $R_1<R_2$, the expected number of slots passed to layer $1$ is the concave function $S_{R_1}(m_2,\ldots,m_t)$. Varying $\lambda_1$ gives every $m_1$ satisfying $0<m_1<S_{R_1}(m_2,\ldots,m_t)$. The full domain is therefore convex, as it consists of the region above $0$ and below a concave function on a convex domain. On this domain the negative semidefinite Hessian gives concavity of $S_q$.

Take $q=1$ and fix an interior count vector $m$. Concavity and $v_j=-\partial S(m)/\partial m_j$ give~\eqref{eq:tangent} for all competing interior counts. Approximating any competing zero or infinite means by positive finite means and applying continuity from Section~\ref{sec:chain} extends the same inequality to the boundary.
\end{proofof}

\end{document}